\documentclass[aps,prd,preprint,preprintnumbers,groupedaddress,nofootinbib]{revtex4-2}
\usepackage[svgnames]{xcolor} % Must load first for [svgnames]

\usepackage[printonlyused,withpage]{acronym} % Include a list of acronyms
\usepackage{amsfonts}
\usepackage{anyfontsize}
\usepackage{bbm}
\usepackage{booktabs} % Required for better horizontal rules in tables
\usepackage{braket}
\usepackage{cancel}
\usepackage{changepage}
\usepackage{colortbl}
\usepackage{enumitem}
\usepackage[mathscr]{euscript}
\usepackage{float}
\usepackage[T1]{fontenc} % Support for more character glyphs
\usepackage{gensymb}
\usepackage[hidelinks]{hyperref} % Handles links and changing link options
\usepackage{listings} % Required for including snippets of code
\usepackage{makecell}
\usepackage{mathtools}
\usepackage[framemethod=tikz]{mdframed} % Fancy framing and shading
\usepackage{microtype} % Slightly tweak font spacing for aesthetics
\usepackage{multirow}
\usepackage{physics}
\usepackage{relsize}
\usepackage{rotating} % Allows tables and figures to be rotated
\usepackage{sansmath}
\usepackage{simplewick}
\usepackage{slashed}
\usepackage{stmaryrd}
\usepackage{subfig}
\usepackage{tcolorbox}
\usepackage{theorem}
\usepackage{tikz}
\usepackage{tikz-feynman,contour}
\usepackage[normalem]{ulem}
\usepackage{xspace} % Intelligent spacing for \institution and \department
\usepackage{yfonts}
\usepackage[vcentermath]{youngtab}

\usepackage{newtxtext,newtxmath}

\usepackage{siunitx}

\tcbuselibrary{theorems}
\usetikzlibrary{decorations.markings}
\usetikzlibrary{shapes.geometric}

\makeatletter
\newcommand*{\transpose}{%
  {\mathpalette\@transpose{}}%
}
\newcommand*{\@transpose}[2]{%
  \raisebox{\depth}{$\m@th#1\intercal$}%
}
\makeatother

\newtcbox{\sln}{colback=Gainsboro,
colframe=Gainsboro}

\tikzset{snake it/.style={decorate, decoration={snake,amplitude=10mm}}}

\tikzset{/pgf/decoration/.cd,
    number of sines/.initial=10,
    angle step/.initial=20,
}

\newdimen\tmpdimen

\pgfdeclaredecoration{full sines}{initial}
{
    \state{initial}[
        width=+0pt,
        next state=move,
        persistent precomputation={
            \pgfmathparse{\pgfkeysvalueof{/pgf/decoration/angle step}}%
            \let\anglestep=\pgfmathresult%
            \let\currentangle=\pgfmathresult%
            \pgfmathsetlengthmacro{\pointsperanglestep}%
                {(\pgfdecoratedremainingdistance/\pgfkeysvalueof{/pgf/decoration/number of sines})/360*\anglestep}%
        }] {}
    \state{move}[width=+\pointsperanglestep, next state=draw]{
        \pgfpathmoveto{\pgfpointorigin}
    }
    \state{draw}[width=+\pointsperanglestep, switch if less than=1.25*\pointsperanglestep to final, % <- bit of a hack
        persistent postcomputation={
        \pgfmathparse{mod(\currentangle+\anglestep, 360)}%
        \let\currentangle=\pgfmathresult%
    }]{%
        \pgfmathsin{+\currentangle}%
        \tmpdimen=\pgfdecorationsegmentamplitude%
        \tmpdimen=\pgfmathresult\tmpdimen%
        \divide\tmpdimen by2\relax%
        \pgfpathlineto{\pgfqpoint{0pt}{\tmpdimen}}%
    }
    \state{final}{
        \ifdim\pgfdecoratedremainingdistance>0pt\relax
            \pgfpathlineto{\pgfpointdecoratedpathlast}
        \fi
   }
}

\pgfdeclaredecoration{completely sines}{initial}
{
    \state{initial}[
        width=+0pt,
        next state=upsine,
        persistent precomputation={\pgfmathsetmacro\matchinglength{
            \pgfdecoratedinputsegmentlength / int(\pgfdecoratedinputsegmentlength/\pgfdecorationsegmentlength)}
            \setlength{\pgfdecorationsegmentlength}{\matchinglength pt}
        }] {}
    \state{upsine}[width=\pgfdecorationsegmentlength,next state=downsine]{
        \pgfpathsine{\pgfpoint{0.25\pgfdecorationsegmentlength}{0.5\pgfdecorationsegmentamplitude}}
        \pgfpathcosine{\pgfpoint{0.25\pgfdecorationsegmentlength}{-0.5\pgfdecorationsegmentamplitude}}
    }
    \state{downsine}[width=\pgfdecorationsegmentlength,next state=upsine]{
        \pgfpathsine{\pgfpoint{0.25\pgfdecorationsegmentlength}{-0.5\pgfdecorationsegmentamplitude}}
        \pgfpathcosine{\pgfpoint{0.25\pgfdecorationsegmentlength}{0.5\pgfdecorationsegmentamplitude}}
}
    \state{final}{}
}

\tikzfeynmanset{ with arrow/.style = {
   decoration={
     markings,
     mark=at position 0.5
          with {\arrow[xshift=1.9mm]{Latex[width=2.75mm,length=3mm]}}
     },
   postaction=decorate}
}

\tikzfeynmanset{ with glarrow/.style = {
   decoration={
     markings,
     mark=at position 0.5
          with {\arrow[white,xshift=3mm]{Latex[width=4.125mm,length=4.5mm]}}
     },
   postaction=decorate}
}

\tikzfeynmanset{ with outarrow/.style = {
   decoration={
     markings,
     mark=at position 0.5
          with {\arrow[xshift=3.35mm]{Latex[width=4.58333mm,length=5mm]}}
     },
   postaction=decorate}
}

\tikzfeynmanset{ bigphoton/.style={
    /tikz/draw=none,
    /tikz/decoration={name=none},
    /tikz/postaction={
      /tikz/draw,
      /tikz/decoration={
        completely sines,
        segment length=3mm,
        amplitude=2.5mm,
      },
      /tikz/decorate=true,
    },
  },
}

\tikzfeynmanset{ roundbigphoton/.style={
    /tikz/draw=none,
    /tikz/decoration={name=none},
    /tikz/postaction={
      /tikz/draw,
      /tikz/decoration={
        full sines,
        segment length=3mm,
        amplitude=1.25mm,
      },
      /tikz/decorate=true,
    },
  },
}

\tikzset{ mega thick/.style= {line width = 3.4pt}
}

\makeatletter
\renewcommand{\fnum@figure}{\textsc{\figurename~\thefigure}} % Make the "Figure 1.1" text in small caps
\makeatother

\lstnewenvironment{pseudoc}{\lstset{frame=lines,language=C,mathescape=true}}{}
\lstnewenvironment{logs}{\lstset{frame=lines,basicstyle=\footnotesize\ttfamily,numbers=none}}{}
\lstnewenvironment{cc}{\lstset{frame=lines,language=C}}{}
\lstnewenvironment{c64}{\lstset{backgroundcolor=\color{c64},basewidth=0.65em,basicstyle=\commodoreface\color{c64light},numbers=none,framerule=10pt,rulecolor=\color{c64light},frame=tb,framexbottommargin=30pt}}{}
\lstnewenvironment{html}{\lstset{frame=lines,language=html,numbers=none}}{}
\lstnewenvironment{pseudo}{\lstset{frame=lines,mathescape=true,morekeywords={learn_string_domain, save_model}}}{}
\lstnewenvironment{pseudoctiny}{\lstset{language=C,mathescape=true,basicstyle=\tiny\sffamily}}{}
\lstnewenvironment{cctiny}{\lstset{language=C,basicstyle=\tiny\sffamily}}{}
\lstnewenvironment{pseudotiny}{\lstset{mathescape=true,basicstyle=\tiny\sffamily}}{}

\begin{document}
\title{The Glu-Winos: Supersymmetric Strong-Weak Bi-adjoints in the MSSM and Dirac Gaugino Models}
\author{Linda M. Carpenter}
\email{lmc@physics.osu.edu}
\author{Katherine Schwind}
\email{schwind.44@osu.edu}
\author{Taylor Murphy}
\email{tmurphy43@cscc.edu}
\affiliation{$^{*\dagger}$ Department of Physics and CCAPP, The Ohio State University\\ 191 W. Woodruff Ave., Columbus, OH 43210, U.S.A.}
\affiliation{ $^{\ddagger}$ Department of Biological and Physical Sciences, Columbus \\ 550 East Spring St.
Columbus, OH 43215, U.S.A.}
\date{\today}

\begin{abstract}
We introduce and implement the glu-wino. This is  a chiral superfield in the (8,3,0) bi-adjoint representation of
the SU(2)$_\text{L}$ and SU(3)$_\text{c}$ gauge groups.  The new chiral field
introduces three new color octet fermions, one is neutral and two charged. The model also introduces an extended octet scalar sector with 2 neutral and 4 charged color octet scalars. The glu-wino interacts with the SM SUSY fields through a  supersoft-like superpotential operator. The operator induces a small mixing of the neutral bi-adjoint with the
MSSM gluino. The operator also introduces a variety of new trilinear interactions involving the bi-adjoints, gluons/gluinos, and electroweak gauge bosons/winos.  We compute the mass spectrum and particle decays in a benchmark scenario, including new gluino decay channels. We also embed the glu-wino into SUSY scenarios with Dirac gauginos, and discuss possible operators and particle couplings. 
\end{abstract}

\maketitle
\newpage

\section{Introduction}

In previous work in effective field theory, the authors have sought to expand the study of exotics by exploring new phenomenological portals to states.  The new states include those in  unusual 
representations in the Standard Model (SM) gauge groups and those in various Lorentz representations\cite{Carpenter:2023giu}\cite{Schwind:2026isl}. The authors have set a particular focus on models of new BSM states in non-standard color representation that are also in higher representations of SU(2)$_\text{L}$\cite{Carpenter:2024hvp}. In the landscape of exotic particle models, those with exotic color octets are a rich source of particle phenomenology. Scalar octets models have been the source of much work in Beyond the Standard Model theory, with interesting collider studies of pure octets in the (8,1,0) representation of the Standard Model gauge groups. Much work has focused on the di-gluon and photon/Z-gluon dimension 5 couplings of these octets\cite{Chen:2014haa}\cite{Gerbush:2007fe}\cite{Carpenter:2015gua}\cite{Plehn:2008ae}.  The Manohar Wise field, in the (8,2,1/2) representation, is a scalar color octet that is also an SU(2) doublet\cite{Manohar:2006ga}. This state has interesting couplings to Standard Model quarks, in addition to dimension 5 couplings to gauge boson pairs \cite{Carpenter:2011yj}\cite{Hayreter:2018ybt}. Among the fermionic color octets in the (8,1,0) representation is of course the gluino. Another exotic fermion octet is the lepto-gluon , the spin 1/2 particle in the (8,2,1/2) or (8,1,1) representations. This particle couples to one SM lepton and one gluon though a dimension 5 effective operator\cite{Goncalves-Netto:2013nla}\cite{Streng:1986my}. 

Models of color octets with higher SU(2) charge present intriguing phenomenological features-though they have not received as much model building attention. In previous work, the authors considered the strong-weak bi-adjoint; this is an exotic particle that is an adjoint of  both SU(3)$_\text{c}$ and SU(2)$_\text{L}$ \cite{Carpenter:2024qti}.  In principle collider accessible bi-adjoints can have  an array of possible hypercharges \cite{Carpenter:2025aaq}. In this work, as in reference \cite{Carpenter:2024qti} we choose to focus on the pure bi-adjoints in the ($8,3,0$) representation  of the SM (SU(3$)_\text{c}\times$SU(2$)_\text{L}\times$U(1$)_Y$) gauge groups.  In previous work, we considered models with spin-0 scalar bi-adjoints in  non supersymmetric scenarios.  In this work, we embed the bi-adjoint as a chiral field in supersymmetric models.  This gives us an interesting theoretically consistent scenario in which to study a model that contains both fermionic and bosonic bi-adjoints-and fits naturally as a theoretical addition into some supersymmetric paradigms.

In this paper we will consider two possible supersymmetric scenarios. In the most minimal model, we add the bi-adjoint alone to the MSSM. In addition to normal  supersymmetric, soft SUSY breaking mass terms,and gauge interactions for the bi-adjoint, we will add a single dimension 4 superpotential operator that couples the bi-adjoint to the MSSM fields. This represents the most concise supersymmetric model in which the bi-adjoint could be included. In the non-minimal SUSY scenario,  we  add the bi-adjoint into  supersymmetric models with Dirac gauginos \cite{Fox_2002}. Dirac gaugino models seem like a natural SUSY scenario in which to embed the bi-adjoint. These types of models contain 3 chiral superfields that are pure adjoints under the 3 SM gauge groups; the color octet (8,1,0), the SU(2) triplet (1,3,0) and pure singlet (1,1,0). The fermionic components of these fields have a Dirac mass for gauginos through a dimension 4 "supersoft" superpotantial operators. The bi-adjoint is, of course, the only other purely adjoint-type chiral field that could be included in supersymmetric models. Further, as we will see, the superpotantial operator through which the bi-adjoint couples is a close analog to the  supersoft operators which produce the Dirac gaugino masses. The bi-adjoint then seems like the most general and natural extension of the Dirac Gaugino model particle content and operator analysis.

Our implementation  of a chiral bi-adjoint supermultiplet adds a spectrum of new particles to supersymmetric models. There are three new color octet fermion states - two with unit charge and one neutral.  We also have six spin-0 color octet particles; a neutral scalar and neutral pseudo-scalar color octet, and two pairs of unit charged spin-0 color-octets. The new superpotential operator couples a chiral bi-adjoint to the SU(2) and SU(3) supersymmetric field strength tensors. This is  the supersymmetric analog  of the dimension 5 di-boson coupling to scalar bi-adjoints in reference \cite{Carpenter:2024qti}. 

 Will will see that many interesting new terms in the Lagrangian are induced by the superpotential operator. This includes  small mixings between the neutral bi-adjoint fermion and the gluino; interactions between the femionic bi-adjoints, gluinos, and electroweak gauge bosons; couplings between the gluinos, scalar bi-adjoints and electroweakinos and more.  We will explore the bi-adjoint couplings, the mass spectrum of the bi-adjoint sector, and discuss new particle decay scenarios in the minimal SUSY scenario. We will also explore the addition of the bi-adjoint to non-minimal Dirac gaugino SUSY scenarios with various parameters. We will write the most general set of bi-adjoint couplings in Dirac gaugino models and briefly discuss the mass spectrum. 

This paper proceeds as follows
in section 2 we introduce the chiral bi-adjoint multiplet. We write a new  coupling in the superpotantial and expand the Lagrangian of the theory. We discuss particle interactions in our our minimal model scenario, the MSSM with a chiral bi-adjoint. In section 3 we study the mass spectrum  of the bi-adjoint sector. In section 4 we discuss benchmark scenarios for particle decays. In section 5 we discuss non-minimal implementations of the bi-adjoint in models with supersymmetric Dirac gauginos. Section 6 concludes.

\section{The Bi-Adjoint Model}

We now introduce a new hypercharge-0 chiral matter field in the bi-adjoint representation
of SU(3)$_\text{c}$ and SU(2)$_\text{L}$. This field, we call the glu-wino, is in the (8,3,0) representation of the Standard Model gauge groups. We denote this superfield as $A$ . As it is an SU(2)$_\text{L}$ adjoint, we can see that
the bi-adjoint contains three charge components:
\begin{equation}
    (A_{+1}, A_{0}, A_{-1}) \ .
\end{equation}

The various charged components of A  are all color octets.  We can represent it in matrix form
\begin{center}
\begin{equation}
\nonumber
\begin{pmatrix}
\frac{A^0}{\sqrt{2}} & A^{+} \\
A^{-} &  -\frac{A^0}{\sqrt{2}} 
\end{pmatrix}
\end{equation}
\end{center}

In a non-supersymmetric theory, this bi-adjoint is
 is interesting because - besides the usual gauge couplings-it couples and decays to SM matter fields only at dimension five. One of the few low-dimension couplings of
a scalar bi-adjoint in a non-supersymmetric theory is a coupling to SU(3) and SU(2) gauge fields
\begin{equation}
 \mathcal{L_I} =  \frac{1}{\Lambda}W_{\mu\nu}G^{\mu\nu}a \ ,
\end{equation}
where a is a spin-0 bi-adjoint and $W_{\mu\nu}$ and $G^{\mu\nu}$ are the SM SU(2)$_\text{L}$ and SU(3)$_\text{c}$ field strength tensors. $\Lambda$ is the effective cutoff for the operator. This operator allows the scalar state to couple to one gluon and one
electroweak gauge boson. 

When this operator is supersymmetrized,
it has a structure similar to that of a Dirac gaugino  supersoft operator \cite{Fox_2002}\cite{Nelson:2002ca}. In the supersoft framework, a chiral matter superfield, S,
in the pure adjoint representation of a SM gauge group is added to the
Minimal Supersymmetric Standard Model (MSSM). There is also a hidden sector U(1) gauge group which gets a supersymmetry-breaking $D$-term vev. The supersoft operator is added to the superpotential:
\begin{equation}
    W_{SS}=\frac{{1}}{\Lambda} W_{\mu\nu}^{1} W_{SM}^{\mu\nu} S \ .
\end{equation}
Lorentz
indices are contracted between the (MS)SM gauge field strength tensor, $W_{SM}^{\mu\nu}$,
and the hidden sector U(1) field strength tensor, $W^1_{\mu\nu}$. SM gauge indices
are contracted between the SM field strength tensor and the new chiral matter field $S$ (each an adjoint under an SM gauge group). The term is R symmetry preserving, the chiral superfield is assigned R charge 0. Once the hidden sector $D$-term is inserted, this becomes a Dirac mass
for the gauginos, which then mix with the chiral matter
fields with the term
\begin{equation}
    L\supset\sqrt{2}\frac{{D^{1}}}{\Lambda}\lambda_{SM}\psi_{A} \ .
\end{equation}
Typically, the
hidden sector U(1) is presumed to be broken at a high  scale. As such,
the propagating components of the gauge field are thought to be integrated
out of theory and are not of phenomenological interest. 

In constructing the model for the (8,3,0) bi-adjoint superfield we can include a superpotential operator which is similar in structure to the supersoft operator, but contains only Standard Model gauge field-strength tensors. In the superpotential at dimension 4 can then couple the bi-adjoint to  one SU(2)$_\text{L}$ and one SU(3)$_\text{c}$ field strength
tensor, suppressed by one power of an effective cut-off. 

\begin{equation}
    W=\frac{{1}}{\Lambda}W_{\mu\nu}G_{ a}^{ \mu\nu  }A ^a \ .
\end{equation}

Where $W_{\mu\nu}$ is the SU(2) field strength tensor, $G_{\mu\nu}$ is the SU(3) field strength tensor and A is the bi-adjoint superfield. In the above equation, Lorentz indices are contracted between the SU(2)$_\text{L}$ and SU(3)$_\text{c}$ gauge
field strength tensors. $\Lambda$ is the effective cut-off. The SU(2)$_\text{L}$ indices are contracted between the
SU(2)$_\text{L}$ field strength tensor and the bi-adjoint. Color indices are
contracted between the SU(3)$_\text{c}$ field strength tensor and the bi-adjoint. This is an R-symmetry preserving operator as we assign the bi-adjoint superfield R charge 0.

In the above operator, unlike the Dirac gaugino operator, all of the components of the SU(2) and SU(3) field strength tensors may remain light enough to be interacting particles in the low energy theory. This gives us many more interaction terms than in Dirac gaugino models, where U(1) gauge field components are integrated out of the theory. The above operator will give us many new types of interaction term. As we will see this  operator will generate
a very small Dirac mass for the standard MSSM gluino. The operator will introduce a small mixing
between the neutral component of the fermionic bi-adjoint and the gluino. But beyond the Dirac mass, our theory will induce trilinear ouplings between the SM gauginos/gauge bosons,
and the fermionic/scalar bi-adjoint fields.

For completeness we may wonder if there are any other effective operators we may write that arise in the superpotential that are of the same dimension as the operator in equation 5. The bi-adjoint model does not admit many superpotantal operators at  dimsion 4.   The supersoft-like operator we have included evolved from a minimal 'bosonic' non-supersymmetric scenario, where we added the minimal operator content to allow a scalar bi-adjoint to decay purely to SM gauge bosons.  We do note the  other operator types that possible at dimensionsion 4 in supersymmetric models

\begin{equation}
W\supset\frac{1}{\Lambda_A}H_d A_{a} A^{a} H_u
+\frac{1}{\Lambda_B}H_u A Q_L \overline{u_R}+\frac{1}{\Lambda_C}H_dAQ_L\overline{d}_R.
\end{equation}

The first operator above  has same R-charge  as the $\mu$-term. It couples an up and down type Higgs to a bi-adjoint pair with SU(3) indices contracted between  the bi-adjoints. 

The last two operators couple a bi-adjoint to a Yukawa trilinear. Each operator contains a quark and anti-quark, fundamental and anti-funadamental of SU(3) whose color indices are contracted with the bi-adjoint. SU(2) indices are contracted between the bi-adjoint, Higgs and left handed quark multiplets. These operators have the same R-charges as the Yukawa terms. If non-zero, these last 2 operators  would induce interactions between the  bi-adjoint components and quarks/ squarks.  

Since we could generate operators of the form of  equation 5 independently from the operators above, we are free to vary the operator coefficients independently. For the duration of this work, we will set the operators in Eqn 6. to zero. In future work we plan to explore more general models with these effective operators turned. We also plan to build  UV models  may illuminate the origins of the  superpotential effective operators.

\subsection*{Dimension 5 Operator Component Expansion}

We begin by breaking the operator shown in Eq. 5 into its components. We first
note that we can expand the chiral bi-adjoint superfield as \cite{Wess:1992cp}
\begin{equation}
A = a + \sqrt{2}\theta\psi_{A}+\theta^{2}F_{A} \ .    
\end{equation}
We also expand the field strength superfields as 
\begin{equation}
    W_{SM}=-i\lambda + \theta D - \frac{{i}}{2} \sigma^\mu \overline{\sigma}^\nu \theta F_{\mu\nu} + \theta^{2} \sigma^{\mu} D_{\mu}\lambda^\dagger \ .
\end{equation}
We briefly note the use of auxiliary fields within each superfield grouping. The bi-adjoint cannot have a vacuum expectation value, and as such will have no $F$-term. The SU(3)$_\text{c}$ field strength tensor must not get a $D$-term vev as
SU(3)$_\text{c}$ must remain unbroken. There will, however, be on-shell interactions from integrating out the SU(3) D-term. The SM SU(2)$_\text{L}$ is broken by the
Higgs sector dynamics and the SU(2)$_\text{L}$ field strength tensor does
acquire a $D$-term given by Higgs vevs. Doing the Grassmann integral, $\int \mathrm{d}^{2}\theta$, and adding conjugate terms
we find a large number of new terms in the Lagrangian. 

Noting that the scalar components of a are complex, we find the terms 
\begin{equation}
    L\supset\frac{{1}}{4\Lambda}W_{\mu\nu}G^{\mu\nu}a_R+\frac{{i}}{4\Lambda}W_{\mu\nu}\tilde{G}^{\mu\nu}a_{I}  \ .  
\end{equation}
These first of these terms couples the real scalar bi-adjoint to the strong and weak
field strength tensors. This term matches with the non-supersymmetric operator given in Eq. 1. The second term is a coupling of the pseudo-scalar
bi-adjoint to the SU(2)$_\text{L}$ and SU(3)$_\text{c}$ field strength tensor and dual field
strength tensor. This latter term has the form of an axion-like coupling.  We then have trilinear coupling as in the diagram below
\begin{center}
\includegraphics[width=0.4\linewidth]{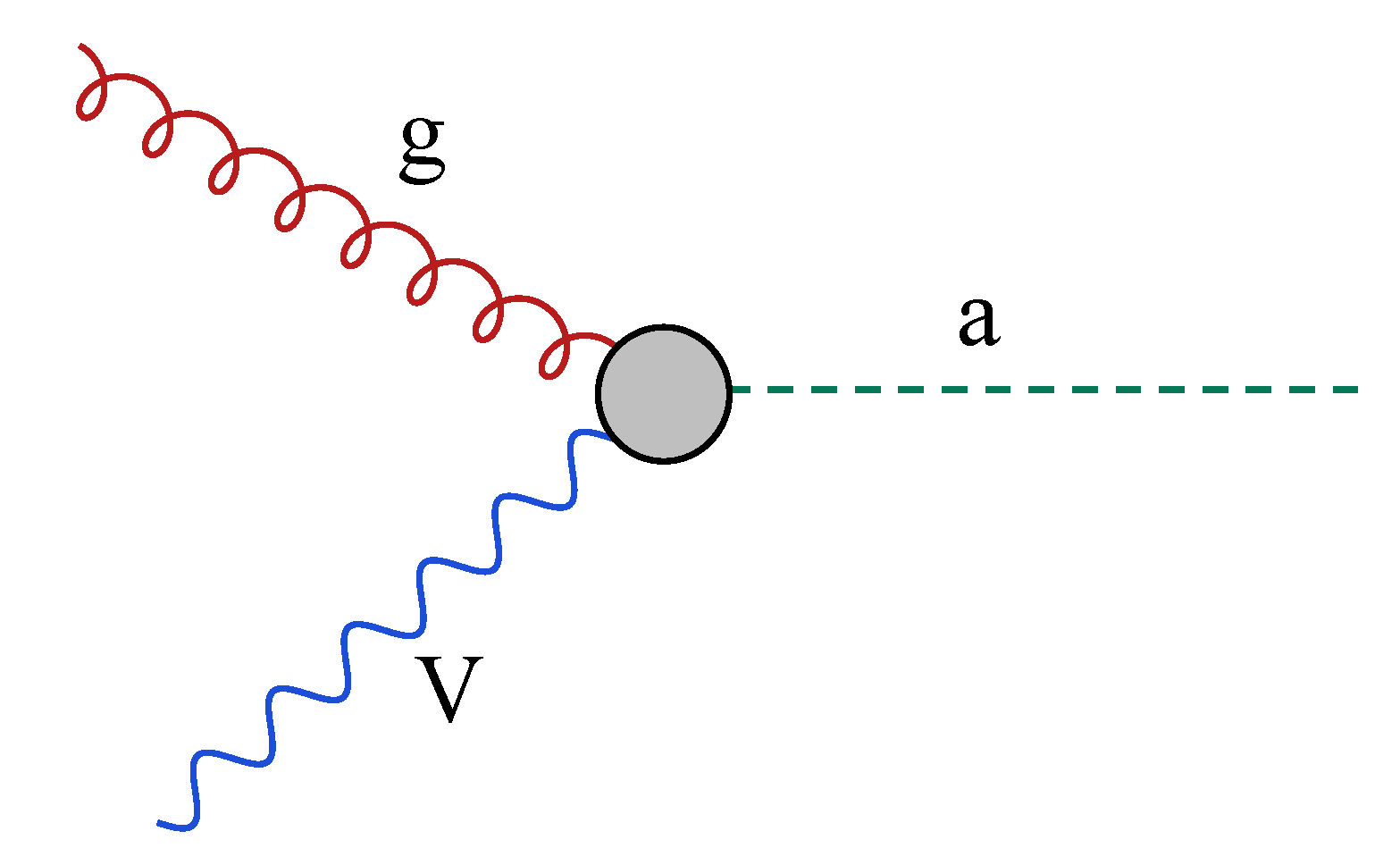}\\Figure 1. Trilinear coupling of real and imaginary components of the scalar a to one gluon and one electroweak boson
\end{center}

By inserting the $D_3$ $SU(2)_\text{L}$ $D$-term, we get a small mixing between the neutral fermionic
component of the bi-adjoint field and the gluino. This mixing is given by
\begin{equation}
    L=\sqrt{2}\frac{{D_{2}}}{\Lambda}\psi_{A0}\lambda_{3} \ .
\end{equation} 
The operator shown in Eq. 10 has the same form as the mass
terms of supersoft supersymmetry which produce Dirac masses for the
MSMM gauginos, and is given by the diagram below.

\begin{center}
\includegraphics[width=0.5\linewidth]{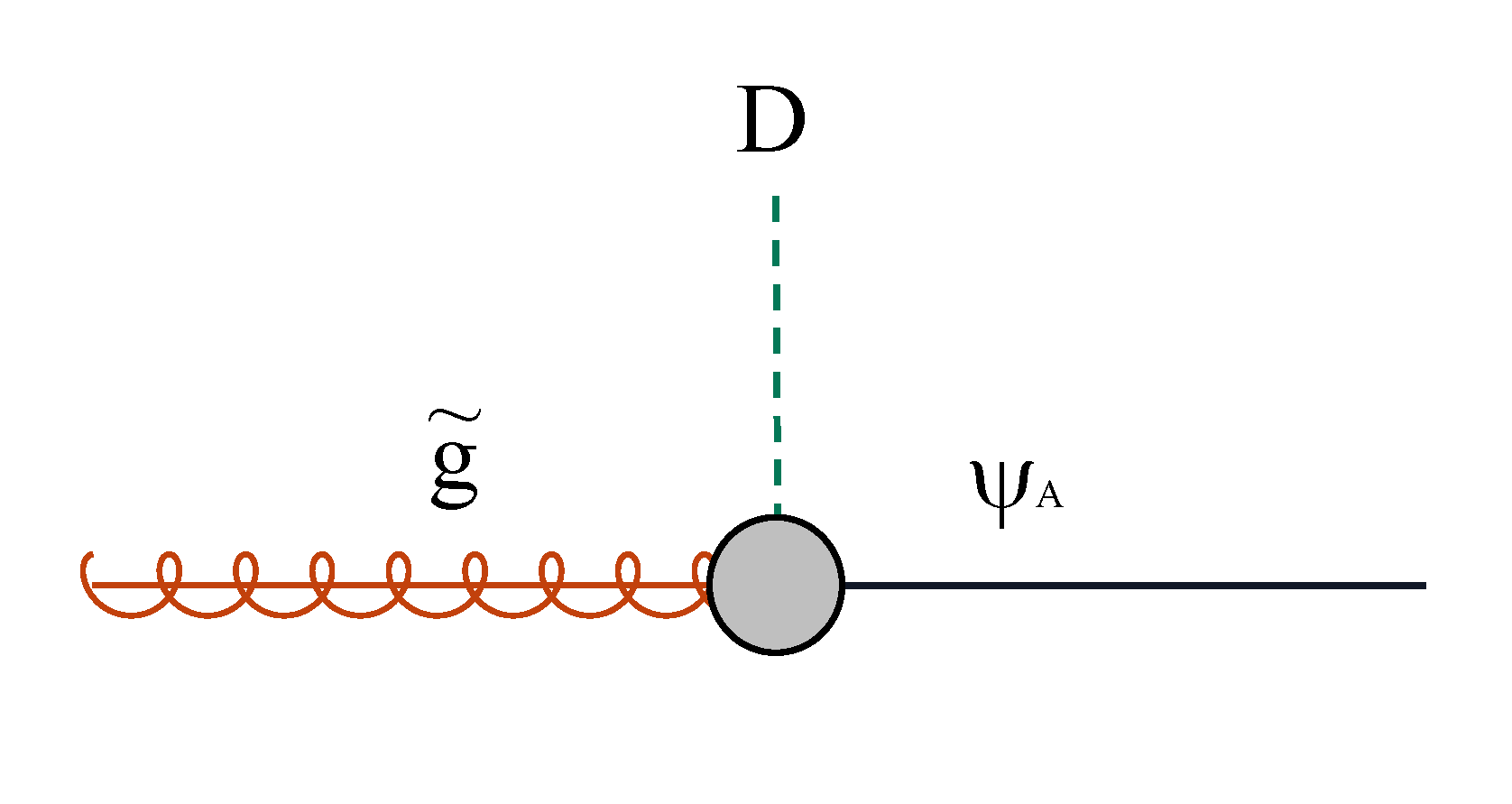}\\
Figure 2. Dirac mass mixing between neutral bi-adjoint fermion and gluino.
\end{center}

Taking care to expand the superpotential in $W_2W_3$ and $\overline{W_2}\overline{W_3}$, while employing the identity $\chi \sigma^{\mu}\overline{\psi}=-\overline{\psi}\sigma^{\mu}\chi$ and integration by parts we obtain
\begin{equation}
    L=-\frac{{2i}}{\Lambda}a_R\overline{\lambda_{3}}\gamma^{\mu} D_{\mu}\lambda_{2}-\frac{{2i}}{\Lambda}a_R\overline{\lambda_{2}}\gamma^{\mu} D_{\mu}\lambda_{3} - \frac{{i}}{\Lambda}\lambda_2 \sigma^{\mu}\overline{\lambda_3}D_{\mu}a_I- \frac{{i}}{\Lambda}\lambda_3 \sigma^{\mu}\overline{\lambda_2}D_{\mu}a_I.
\end{equation}
Here, the scalar and pseudoscalar components of the chiral superfield
couple to one gluino and one SU(2)$_\text{L}$ gaugino. This gives a direct coupling
between a gluino, a weakino, and the scalar bi-adjoint. This can introduce new decay channels for the gluino.

The interactions above contain a covariant derivative so they also give rise to four particle vertices involving two gaguinos the real/imaginary scalar bi-adjoint and an electroweak gauge boson or gluon. The three point vertex is given by the diagram below

\begin{center}
\includegraphics[width=0.4\linewidth]{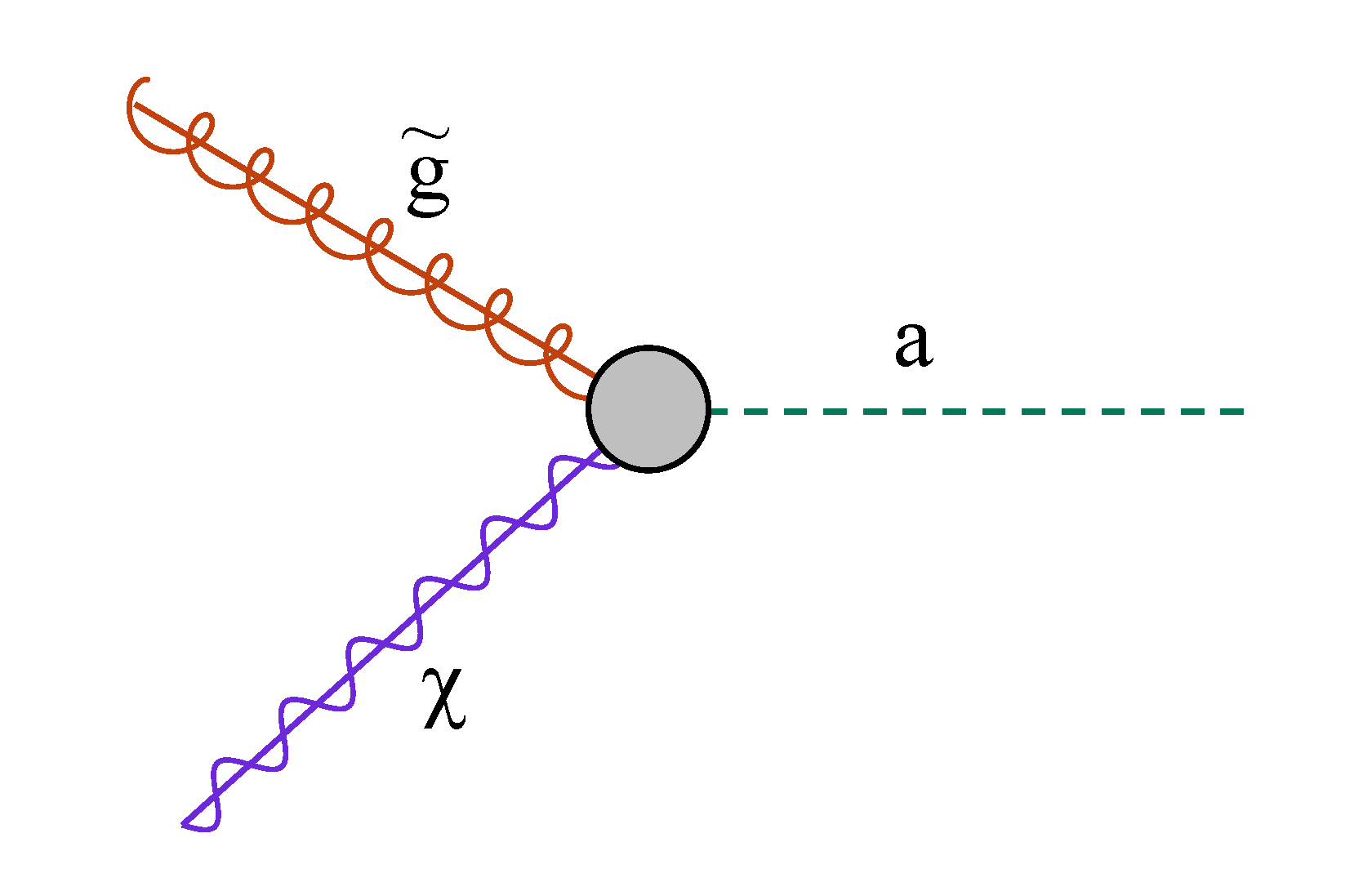}\\
Figure 3. Trilinear interaction between scalar bi-adjoint, gluino and electroweakino.
\end{center}

Finally, we find the term
\begin{equation}
    L=\frac{{i\sqrt{2}}}{\Lambda}\psi_{A}\lambda_{3}\sigma^{\mu\nu}W_{\mu\nu}+\frac{{i\sqrt{2}}}{\Lambda}\psi_{A}\lambda_{2}\sigma^{\mu\nu}G_{\mu\nu} \ .
\end{equation}
This gives a coupling between a bi-adjoint fermionic state, a gluino, and
an SU(2)$_\text{L}$ gauge boson. It also gives a coupling between a bi-adjoint fermion,
a weakino, and a gluon. We see, once again, that this operator may introduce new decay
mechanisms for the standard gauginos. The interactions are given by the diagrams below

\begin{center}
\includegraphics[width=0.3\linewidth]{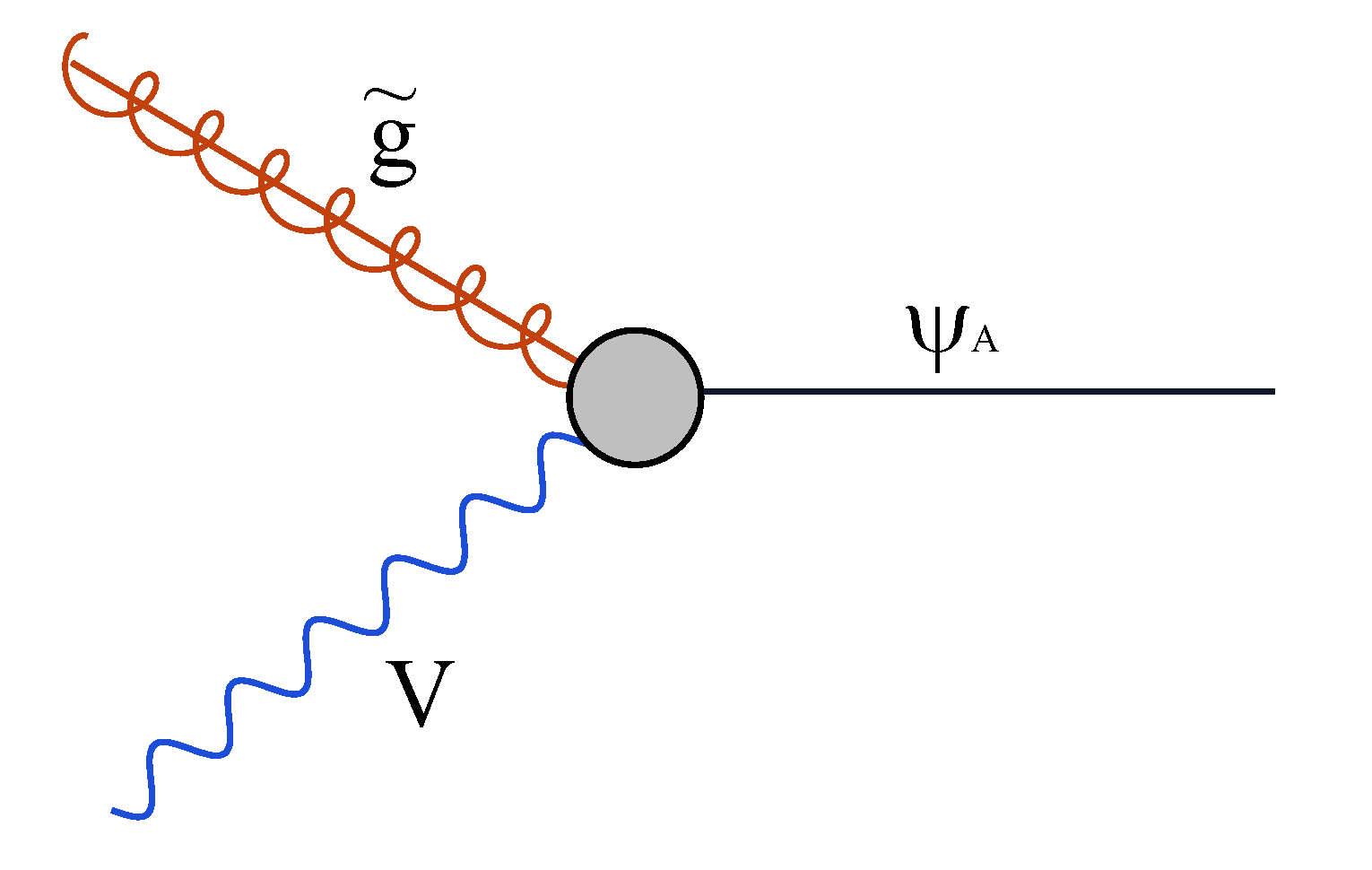}~~~~~~~
\includegraphics[width=0.3\linewidth]{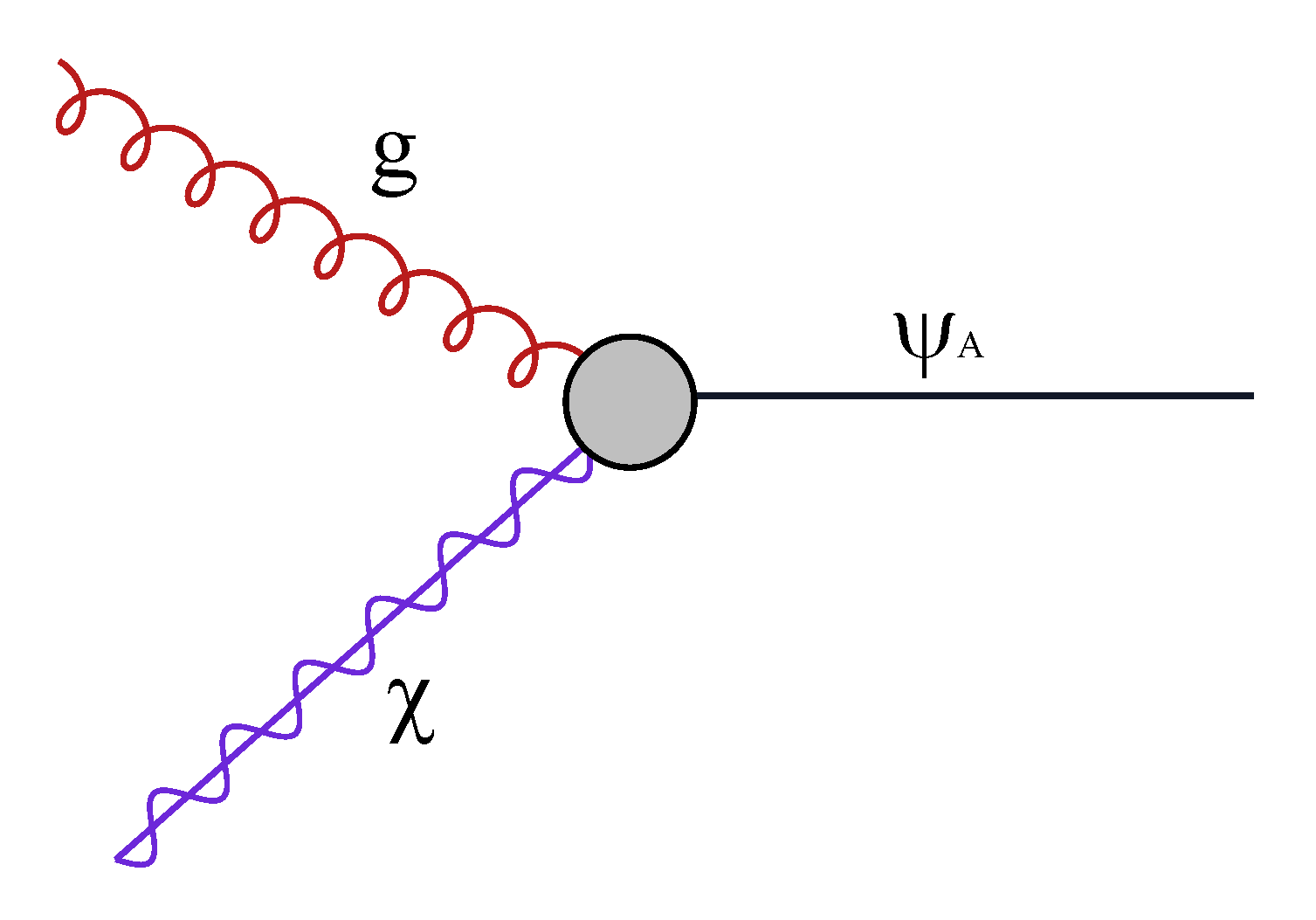}\\
Figure 4. Trilinear interaction between the fermionic bi-adjoint gluino and electroweak gauge boson (left) and fermionic bi-adjoint gluon and electroweakino (right)
\end{center}

There are two additional operators that follow from integrating out the SU(3) D-term following \cite{Fox_2002}.
Offshell, the operator leads to the Lagrangian term $\sqrt{2}\frac{D_2}{\Lambda}(a+a^{\dagger})D_3$. Once we solve the equations of motion for $D_3$ we have two on-shell terms. One will be a mass term for the scalar bi-adjoints, and the other will be a coupling between the scalar bi-adjoint and the squarks $\sqrt{2}\frac{D_2}{\Lambda}(a+a^{\dagger})\Sigma_i \tilde{q_i}^\dagger \tau_a \tilde{q_i}$.

Now that the interactions have been enumerated, we will discuss the mass spectrum of the bi-adjoints

\section{Fermion Masses and Gluino Mixing}

As noted, due to the presence of the SU(2)$_\text{L}$ $D$-term in Eq. 10, there is a small
amount of mixing between the neutral component of the bi-adjoint fermion
$\psi_{A}^{0}$ and the gluino. The gluino-bi-adjoint Dirac mass that
results is small, of order $\frac{{D_{2}}}{\Lambda}$. The relevant SU(2)$_\text{L}$
$D$-term is 
\begin{equation}
D_2=\frac{g_2}{2}(h_{u}^{2}-h_{d}^{2}).
\end{equation}
The D term vanishes at tan$\beta=$1. In the large tan$\beta$ limit the D-term
is maximally in the range of just less than 10000 $\mathrm{GeV}^{2}$.
For cutoffs in the multi- TeV range this gives a maximal mass term of order
a few GeV.  Below we have contour plotted the Dirac mass in the tan$\beta$ vs $\Lambda$ plane. 

\begin{center}
\includegraphics[width=0.35\linewidth]{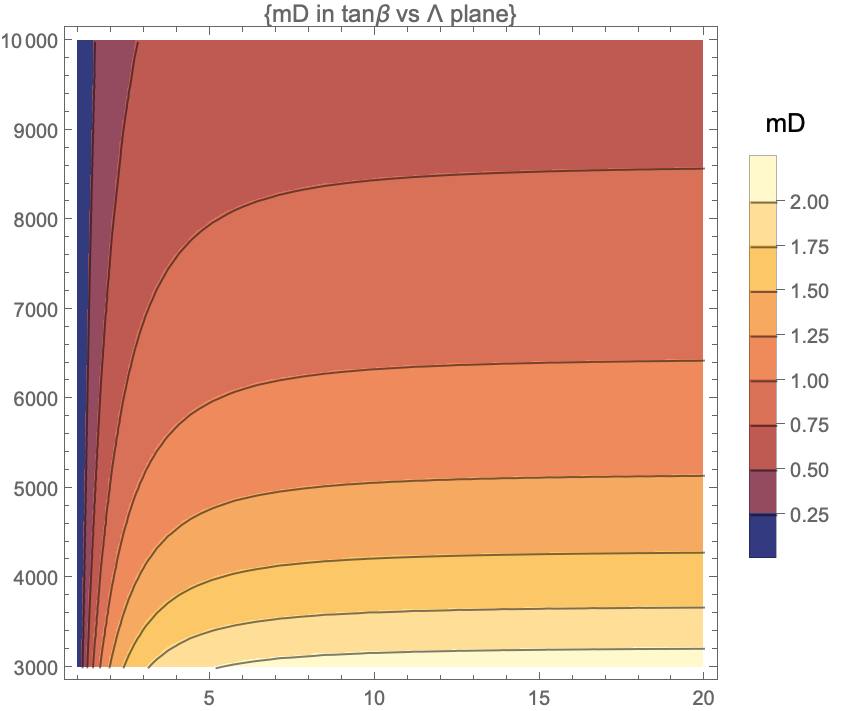} \\
Figure 5. Contour Plot of Dirac mass in tan$\beta$ vs $\Lambda$ mass plane. Values are maximally in the few GeV range. 
\end{center}

Since A is an adjoint under both strong and weak gauge groups we can include a supersymmetric mass for the bi-adjoint in the superpotantial:
\begin{equation}
W\supset MAA
\end{equation}
where SU(3) and SU(2) indices are contracted between bi-adjoints. We note this is an inherently $R$-symmetry breaking mass if A has R charge 0.

In addition we may include a SUSY breaking Majorana mass-term for the gluinos
\begin{equation}
\mathcal{L}\supset M_3\lambda_3\lambda_3
\end{equation}
which is also R-symmetry breaking.

With the mass terms above and the Dirac mass, we can then compute the masses of the neutral SU(3) octet fermions. There are two mass eigenstates given by

\begin{equation}
    m_{1,2}=\frac{1}{2}\left(M + M_{\tilde{g}} \pm\sqrt{\left(M+M_{\tilde{g}}\right)^{2}-4\left(MM_{\tilde{g}} -m_D^2\right)}\right)
\end{equation}

For TeV-scale gluinos and glu-winos this leads to a tiny order $10^{-3}$ mixing of the neutral bi-adjoint fermion and the gluoino.  The gluino must get the bulk of its mass from the Majorana term $M_g$ from a  separate
mass giving mechanism (for example gauge mediation ). The charged fermion masses are given by the supersymmetric mass term M.

\section{Scalar Mass Spectrum}
We now discuss the mass spectrum of the scalar bi-adjoint states. There are 6 scalar bi-adjoints. The SU(2) triplet contains 3 components, each of these is complex with real and imaginary parts, making 6 scalar bi-adjoints in all. Of these, we will have 4 charged and two neutral components. We denote the scalar bi-adjoint multiplet as a. 

 We can include in the Lagrangian soft SUSY breaking masses for the bi-adjoint scalars. One will be proportional to the bi-linear $aa^{\dagger}$ and another to the bi-linear $aa$. To these mass terms we add the fermionic Dirac mass, supersymmetric bi-adjoint mass and soft breaking gluino mass from above.  This yields a total Lagrangian
\begin{align}
\begin{split}
    L=&M_{g}\lambda_{3}\lambda_{3} + M\psi_{A}\psi_{A} + m_D\lambda_3\psi_A^0
    %+ \frac{{D^{1}}}{\Lambda}\lambda_{SM}\psi_{A} + \frac{D_2}{\Lambda}\psi^0_{23}\lambda_3
    \\
    &+ M^{2}aa^{\dagger} + m_{s}^{2}aa^{\dagger} + (m_{a}^{2}aa   + h.c. ) + m_D^2 (a+a^\dagger)^2
    \end{split}
    \end{align}

In the above Lagrangian $\lambda_3$ denotes the gluino, $\psi_A$ is the fermionic bi-adjoint and $a$ denotes the scalar bi-adjoint.  The terms containing $m_S$ and $m_a$ are  supersymmetry breaking mass terms for the scalar bi-adjoints. These two types of soft breaking mass  will be familiar from the chiral adjoints in Dirac gaugino models\cite{Fox_2002}. As in Dirac gaugino models, $m_a$ splits the  masses of the real and imaginary components of the scalars $a$. We will also see that $m_a$ contributes to the mass splitting of the charged bi-adjoint scalar states. The last term is familiar in Dirac gaugino models and evolves from the dimension 4 superpotential operator by integrating out the SU(3) D-terms. This term also splits the masses of real and imaginary components. 

The masses of the real and imaginary components of the neutral bi-adjoint
scalars are given by
\begin{align}
\begin{split}
    m^2_{a^0_{R}} = M^2 &+ m_{s}^{2} + m_{a}^{2} +m_D^2 \\ &\mathrm{and} \\ m^2_{a^0_{I}}=M^2 &+ m_{s}^{2}-m_{a}^{2}
\end{split}
\end{align}

We see that by choice of signs for $m_{S}^{2}$ and $m_{a}^{2}$, we
can choose either the real or imaginary components of the bi-adjoint
multiplet to be the heaviest. This is a phenomenological result similar
to what happens in models with Dirac gauginos-where the masses of
real or imaginary components of the SM adjoint chiral fields may be
split in either direction.

While there are no super-potential terms that can couple the scalar
bi-adjoints to the Higgs fields at tree level, there are scalar potential
couplings through the SU(2)$_\text{L}$ $D$-terms. The SU(2)$_\text{L}$ $D$-term interactions are given by

\begin{align}
V_D=\frac{g^2}{8}\{|H_1^0|^2-|H_2^0|^2+|H_2^{+}|^2-|H_1^{-}|^2 +2|a^{+}|^2-2|a_{-}|^2\}^2 \\
\nonumber 
+ \frac{g^2}{2} |H_1^0H_1^{- \dagger}H_2^{0 \dagger} H_2^{+ } +\sqrt{2}a^0a^{- \dagger} - \sqrt{2}a^0a^{+}|^2
\end{align}

The  $D$-term potential is similar to that of a SU(2)/Higgs Triplet Extended MSSM \cite{Diaz-Cruz:2007rcq}. The D term potential has several consequences. First, we see the D term potential contains a 4 point vertex that couples the charged and neutral bi-adjoints to the charged Higgs and the CP even Higgses.  Once the Higgs vevs are inserted this becomes a three point coupling between the charged Higgs, and the charged and neutral bi-adjoints. Depending on mass splittings and the charged Higgs mass this process could contribute to the decays of the bi-adjoint states. Current charged Higgs bounds in the moderate tan$\beta$ 2-10 range are as low as 200 GeV\cite{Li:2024kpd}.

We also find that the  D-term potential induces a small mass splitting between the various charged components of the bi-adjoint scalar once Higgs vevs are inserted. The neutral bi-adjoint receives no mass correction from the D-terms, while the charged states get split mass squared contributions of size $ \mp \frac{g^2}{2}(v_u^2-v_d^2)$. This splitting goes to zero as tan$\beta \rightarrow 1$.

One may worry that the D-term potential contributes to the Higgs coupling to gluons and photons. One can see that this occurs through one loop though triangle diagrams involving the three point vertex between the neutral Higgs and charged bi-adjoints. Two comments are in order, first we have a good handle on the contribution of scalar color adjoints to Higgs parameters. We find that these are not too great for reasonable coupling and octets masses in the  TeV range.\cite{Cao:2013wqa}\cite{Boughezal:2010kx} Second, our model may yield even more wiggle room in this case.  Due to the sign difference in the coupling of the charged states, we see that this contribution due to charged octets significantly cancels, and will be proportional to the mass splitting between the charged states. There is much parameter space in which the mass splitting can be much smaller than the charged scalar masses themselves. 

Since the glu-wino is a complex SU(2) adjoint, there are 4 charged scalar states.  In the SU(2) triplet we have 3 components. Defining $a^+=\frac{1}{\sqrt{2}}(a_1+ia_2)$, and $a^-=\frac{1}{\sqrt{2}}(a_1-ia_2)$ for complex $a_1 $ and $a_2$ we have four charged states, $a^{+}, a^{+ \dagger},a^{-}, a^{- \dagger}$.
In general the two by two mass matrix for the real charged states in the basis $(a^{+}, a^{- \dagger})$ are given by

\begin{center}
\begin{equation}
\nonumber
\begin{pmatrix}
M^2+m_s^2-\frac{g^2v^2cos2\beta}{2} &m_a^2+m_D^2  \\
m_a^2+m_D^2 & M^2+m_s^2+\frac{g^2v^2cos2\beta}{2} 
\end{pmatrix}
\end{equation}
\end{center}

The mass squareds of the pairs of charged states may be split, with mass eigenvalues
\begin{align}
m^2_{a^{\pm}_2} = M^2+m_s^2 + \sqrt{\frac{g_2^2}{4}v_h^2cos^22\beta+(m_a^2+m_D^2)^2}\\
\nonumber m^2_{a^{\pm}_1} = M^2+m_s^2 - \sqrt{\frac{g_2^2}{4}v_h^2cos^22\beta+(m_a^2+m_D^2)^2}
\end{align}

As a demonstration of the parameters that lead to typical charged scalar mass splitting, we contour plot below masses of the two charged bi-adjoint states. In the plots below we have set the SUSY breaking mass $m_s^2=0$. We have chosen a Majorana gluino mass of 2500 GeV and $\Lambda=5TeV$. The contours show masses heavy(right) and light (left) charged bi-adjoint states over the $M$ vs $m_a$ mass plane. The mass parameters are given in GeV. 

\begin{center}
\includegraphics[width=0.4\linewidth]{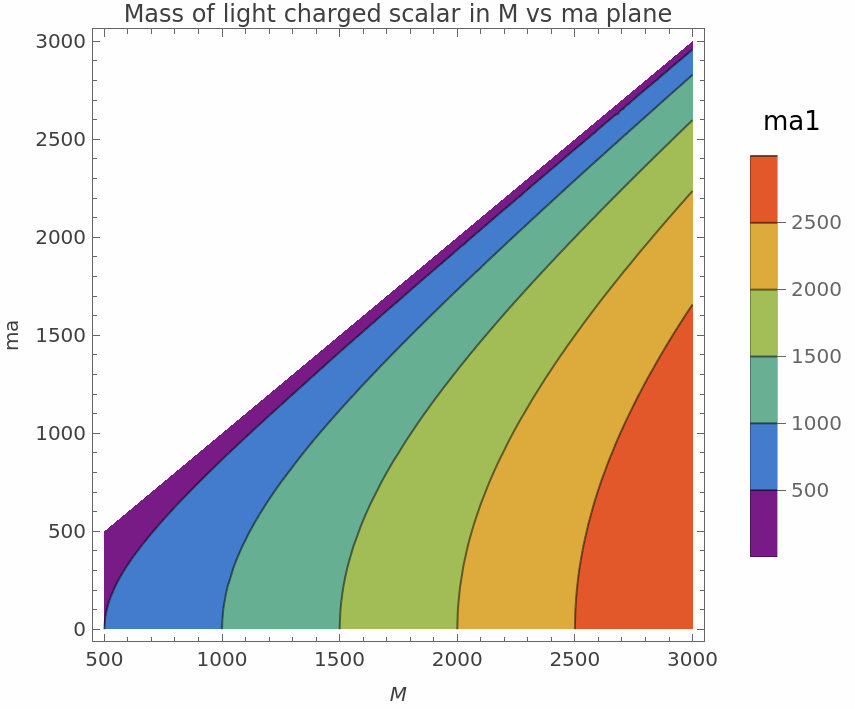}~~~~\includegraphics[width=0.4\linewidth]{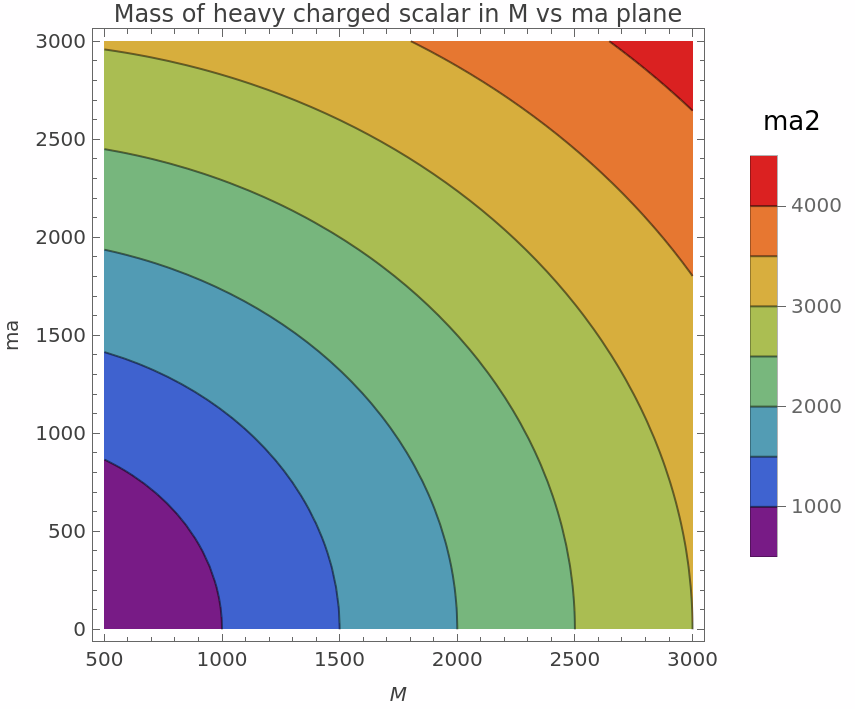} \\
Figure 6. Contour plot of light(left) and heavy(right)charged bi-adjoint scalar masses in the M vs. $m_a$ mass plane.
\end{center}

The third contour plot below shows the mass splitting $\delta m $ between the heavy and light charged states in the M vs $m_a$ mass plane. Note that values of $m_a>M$ are forbidden as the light state gets negative mass squared and break electromagnetism and SU(3).\\

\begin{center}
\includegraphics[width=0.45
\linewidth]{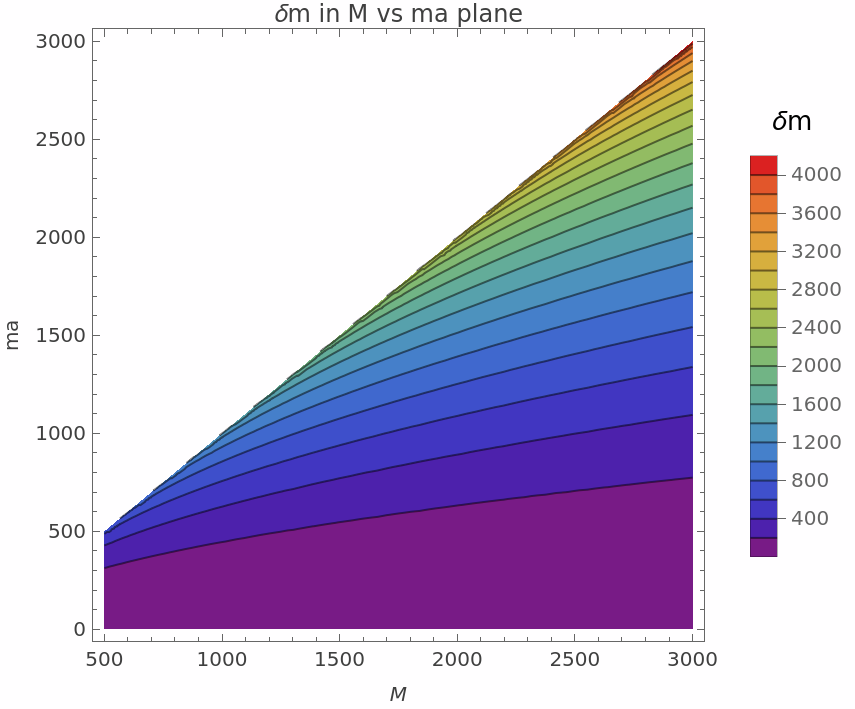}\\
Figure 7. Contour plot of charged bi-adjoint scalar mass splitting in the M vs. $m_a$ mass plane.
\end{center}

We can see that the mass splitting goes to zero as the soft breaking parameter $m_a$ gets very small. For larger values of $m_a$ we can see from equations 18 and 20 that the heavy and light charged scalar masses converge with the split masses of the real and imaginary components of the neutral bi-adjoint scalars.

In the special case that $m_a$=0 the masses of real and imaginary neutral bi-adjoints scalars are equal.  In this case the mass splitting between the charged bi-adjoints comes entirely from the SU(2) D-term potential. The mass splitting between the heavy-charged and neutral, and light-charged and neutral scalar masses is equal. In  the special case that $m_a=0$, we contour plot below the mass splitting $\delta m$ between charged scalar states in the plane of  supersymmetric mass M vs tan$\beta$. Here we use $\Lambda=5TeV$. \\
\\

\begin{center}
\includegraphics[width=0.4\linewidth]{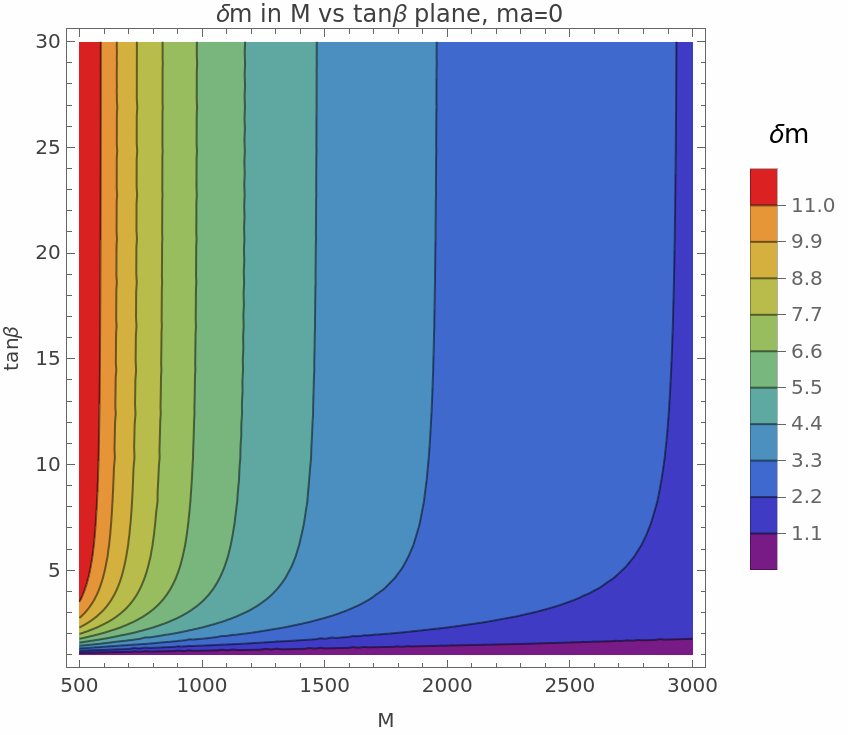}\\
Figure 8. For $m_a=0$ contour plot of charged bi-adjoint mass splitting $\delta m$ in M vs. tan$\beta$ plane.
\end{center}

The mass splitting falls with increasing mass M, as we can see from Taylor expanding the charged scalar masses. The mass splitting is a few GeV when the charged scalars are in the multi-TeV range. 

Below we plot a mass splitting scenario with $m_a=0$, the supersymmetric bi-adjoint mass M set at 2 TeV and $\Lambda$=5TeV. We plot the charged and neutral bi-adjoint scalar masses as a function of tan$\beta$

\begin{center}
\includegraphics[width=0.6
\linewidth]{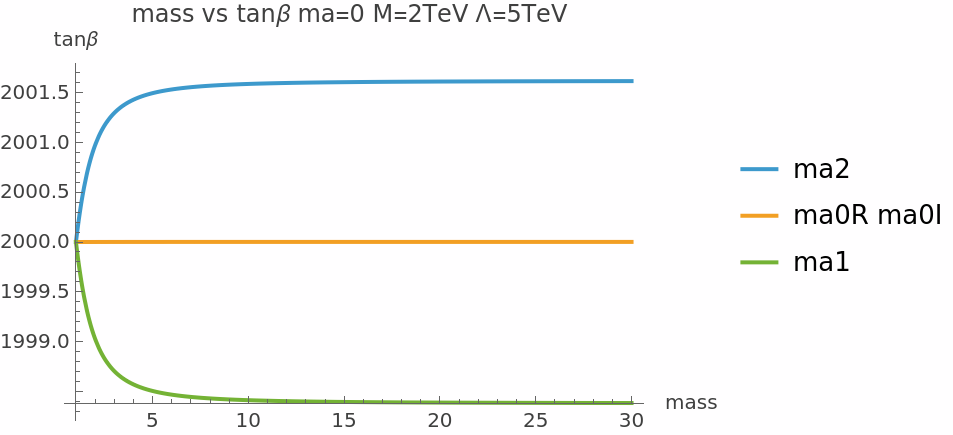}\\
Figure 9. charged and neutral bi-adjoint masses as a function of tan$\beta$ for $m_a=0$ and M=2000 GeV.
\end{center}

Above we see that the charged state mass splitting goes to zero as tan$\beta\rightarrow$ 1. The maximal mass splitting for 2 TeV scalar charged scalars is a few GeV.

\section{ Decay Scenarios}
We now explore the particle decay phenomenology. Even though we have only added one new chiral multiplet, we have seen that there resulting SUSY spectrum is complex. There are many possible mass hierarchies. To demonstrate the most interesting phenomenological features of the model We will choose a simplified mass spectrum.  

A plausible mass spectrum is to set the low energy particles in the mass spectrum as the   bi-adjoint fermions, bi-adjoint scalars and the gluino with a wino LSP. The masses of the other superpartners will be set to a higher mass scale. Masses of the  squarks will be set above the gluino along with the sleptons. Masses of the Higgsino and bino can be set high to keep the LSP very wino-like. Charged Higgses can safely also be set in the multi-TeV range. A heuristic of the mass spectrum is below.

\begin{center}
\includegraphics[width=0.2\linewidth]{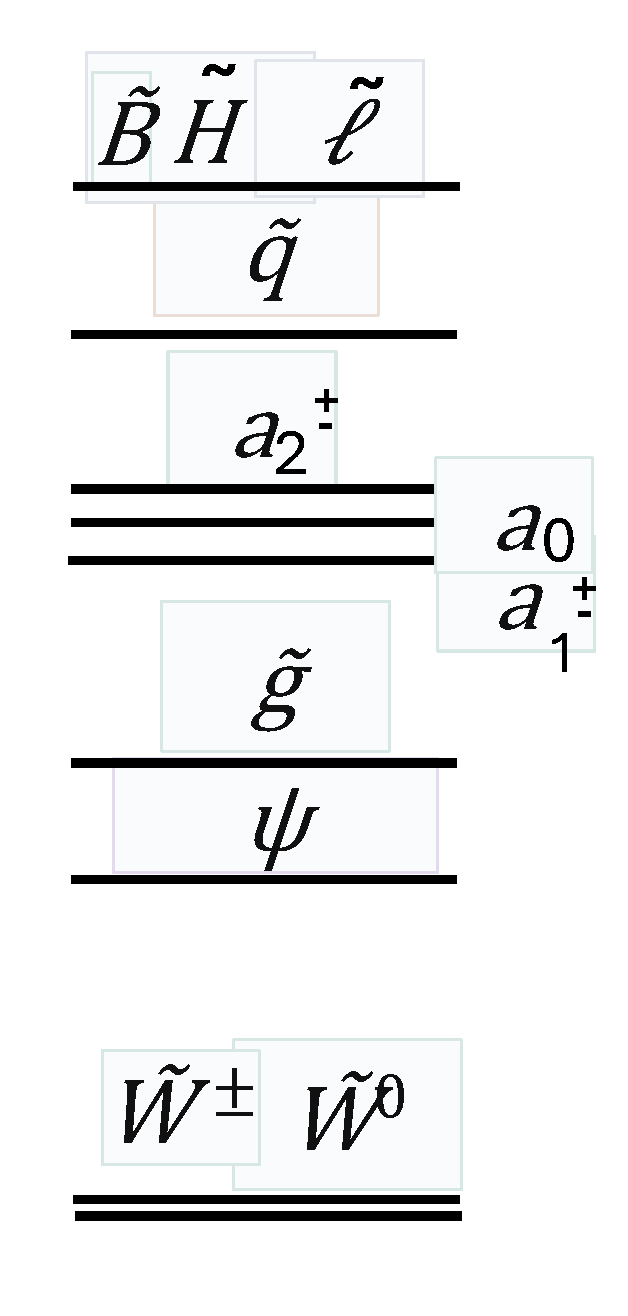}
\end{center}

Even in the simplified spectrum we can choose different mass hierarchies between the scalar bi-adjoints, fermionic bi-adjoints and gluinos. In this benchmark we will choose the masses of the scalar bi-adjoints to be heavier than the  gluinos, which will be heavier than the fermionic bi-adjoints. The wino-LSP will be the lightest superpartner state. In the table below we give the mass spectrum as a function of our benchmark point mass parameters.

\begin{table}[h!]
    \centering
    \begin{tabular}{|c|c|}
    \hline
     Bench Mark 1  &  Masses\\
         \hline
    $m_{a_{1,2}} > m_{\tilde{g}} > m_{\Psi}$  &  $m_{\tilde{g}}=2500 GeV$ \\
    $tan\beta=10$  &   $m_{a^{\pm_1}}$=2800 GeV \\
    $M_3=2500$ GeV  &  $m_{a^{\pm_2}}$=2802 GeV \\
    $M=2000$ GeV  &   $m_{\psi}=2000 GeV$ \\
    $m_a=0$  &  $m_{a^{0}_R}$=2801 GeV \\
    $m_s=1959 GeV$ &  $m_{a^{0}_R}$=2801 GeV \\
    $m_{\chi}$=700 GeV &  $m_{a^{0}_I}$=2801 GeV \\
    \hline
    \end{tabular}
    \caption{Parameters and Masses in Benchmark point}
\end{table}

We have chosen to set $m_a=0$ to minimize the mass splittings between the charged bi-adjoint scalars, and the real and imaginary neutral bi-adjoint scalars. We have chosen a gluino mass of 2500 GeV, this is set slightly above the current LHC lower mass bounds in the 2 TeV range ,which avoid the most stringent LHC constraints \cite{ATLAS:2026hws}. The wino-like mass has been set at 700 GeV. This avoids the current LHC lower bounds on pure wino LSPs from disappearing track searches \cite{ATLAS:2026hnb}\cite{CMS:2023mny}. Wino-like LSPs have very mass degenerate charged and neutral states, without mixing with the bino/Higgsinos, the charged wino will be long lived and thus subject to long lived particle searches. Here we have taken the most conservative mass limit. We leave the effective cut-off $\Lambda$ as a free parameter. We know that it controls the very small Dirac mass which given that other mass parameters of the theory is so tiny that it is negligible. The parameter, however will determine the coupling strengths of particles in the spectrum. We will see how the decay patterns change as we vary $\Lambda$.

The coupling in equation 12 allows a two body decay of the gluino to a bi-adjoint fermion and an electro-weak gauge boson, $\tilde{g}\rightarrow \psi_A+V$. We can compute the two body decay widths of the gluino into a neutral fermion and a photon or Z boson, or into a charged fermion and a W boson. These decay widths are given below

\begin{equation}
\Gamma_{\psi \gamma}= sin_w^2\frac{2}{\pi}\frac{m_{\tilde{g}}^3}{\Lambda^2}(1-\frac{m_{\psi}^2} {m_{\tilde{g}}^2})^3
\end{equation}
\begin{equation}
\nonumber \Gamma_{\psi Z}= cos_w^2\frac{2}{\pi}\frac{m_{\tilde{g}}^3}{\Lambda^2}F(\frac{m_Z^2}{m_{\tilde{g}}^2},\frac{m_{\psi}^2}{m_{\tilde{g}^2}})
\end{equation}
\begin{equation}
\nonumber \Gamma_{\psi W}= \frac{4}{\pi}\frac{m_{\tilde{g}}^3}{\Lambda^2}F(\frac{m_W^2}{m_{\tilde{g}^2}},\frac{m_{\psi}^2}{m_{\tilde{g}^2}})
\end{equation}
where
\begin{equation}
F(x,y)=\sqrt{1-2(x+y)+(x-y)^2}[(1-y)^2-\frac{x}{2}(1-6\sqrt{y}+y)-\frac{x^2}{2}]
\end{equation}

The form of these decay widths is very similar to those known in supersymmetric axion models where a SM gaugino decays to an axino and SM vector boson\cite{Covi:2001nw}. There is a substantial fraction of parameter space for which these direct decays of the gluino to the bi-adjoint fermions beat the standard 3 body decay of the gluinos to two quarks and weakino through offshell quarks. The form of three body gluino decay width is well known \cite{Sato:2012xf}.  When $m_{\tilde{q}} > m_{\tilde{g}}$ with wino-like LSP, the gluino decay width into the 4 light quark flavors is given by 
\begin{equation}
\Gamma(\tilde{g}\rightarrow q\overline{q}\chi) =\frac{g_3^2 g_2^2}{512\pi^3}\frac{m_{\tilde{g}}^5}{m_{\tilde{q}^4}}(f(x)+\sqrt{2}g(x))
\end{equation}
where
\begin{align}
f(x)=1-8x-12x^2Log(x)+8x^3-x^4 \\
\nonumber g(x)=1+9x+6x Log(x)-9x^2 + 6x^2 Log[x] - x^3
\end{align}

For values of $\Lambda$ in the 5-20 TeV range decays of gluinos to bi-adjoint fermions beat three body squark decays. In the figure below we have contour plotted the gluino branching fraction $\Gamma({\tilde{g}\rightarrow \psi V})/\Gamma(\tilde{g})_{total}$ in the plane of effective cutoff vs squark mass. Here we have set the gluino mass at 2.5 TeV, with the wino-like LSP set to a mass of 700 GeV.

\begin{center}
\includegraphics[width=0.5\linewidth]{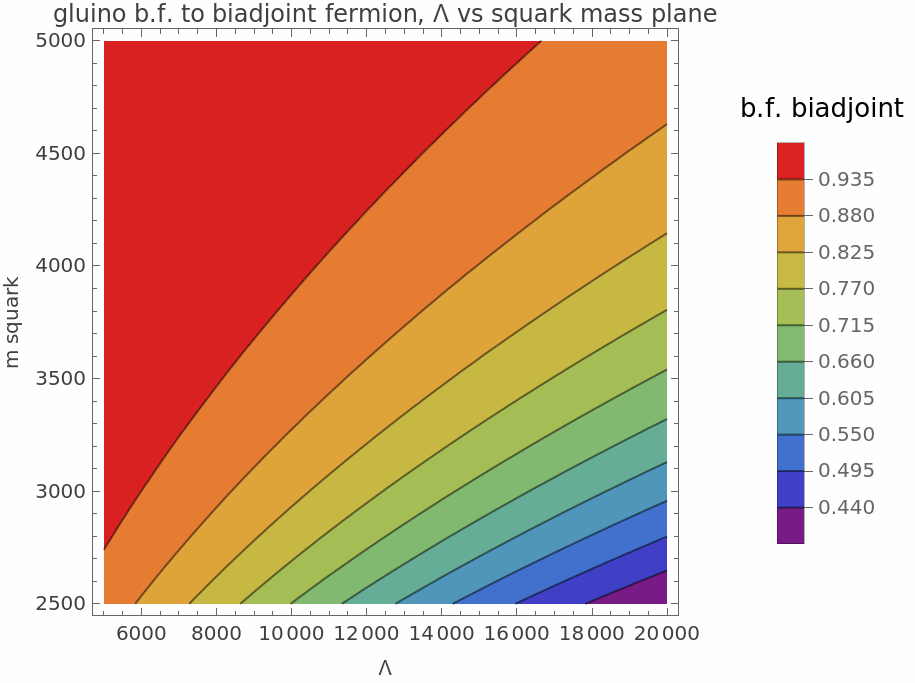}\\
Figure 10. Branching fraction of gluino to bi-adjoint fermion and SM vector boson over the $\Lambda$ squark-mass plane in Benchmark Point 1.
\end{center}

We see that the bi-adjoint decay channel dominates the branching fractions unless the squark masses lie close to the gluino threshold and the effective cut-off is simultaneously in the multi 10's of GeV range.  In the parameter space of four light flavor quark decays we are implicitly assuming the stop and sbotton squark masses are set to a higher mass scale than the light flavor squarks.  The gluinos have multiple decays through the fermionic bi-adjoints, $\tilde{g}\rightarrow \psi^0_A Z$, $\tilde{g}\rightarrow \psi^0_A \gamma$,  $\tilde{g}\rightarrow \psi^{\pm}_A W^{\mp}$. Of these branching fractions, across the parameter space in the contour plot where fermionic bi-adjoints are much heavier than SM gauge bosons, the ratios of these branching fractions where nearly constant, the W channel takes up nearly 70 percent, $\gamma$ channel about 10 percent, and Z channel about 20 percent of the $\tilde{g}\rightarrow \psi+V$ decays.  

In this scenario where $m_{a^{\pm},a^0}>m_{\tilde{g}}>m_{\psi}$ the decays of the bi-adjoint fermions are almost entirely dominated by the two body decay channel into a gluon and electroweakino $\psi_A \rightarrow g + \chi$. These decay channels are enabled by the same coupling in equation 12, and are thus proportional to a factor of $\frac{1}{\Lambda^2}$. Decays through the off-shell scalar bi-adjoint and electroweakino $\psi\rightarrow a^{*}\chi\rightarrow gV\chi$ are suppressed by two things. These decays are suppressed by two powers of the effective cut-off, and they are additionally suppressed by a three body phase space factor. They therefore remain subdominant to the two body decay above even though they originate from tree level gauge interactions. 

The neutral glu-wino decays almost exclusively via $\psi_A^0\rightarrow g \chi_1^0$, while the charged components decay $\psi^{\pm}\rightarrow g \chi_1^{\pm}$. The neutral fermionic bi-adjoint decay width to gluon neutralino is given by

\begin{equation}
\Gamma(\psi_0\rightarrow g \chi_1^0)=\frac{m_{\psi^0_A}^3}{\pi \Lambda^2}(1-\frac{m_{\chi}^2}{m_{\psi^0_A}^2})^3
\end{equation}

Again, this decay width is very similar to supersymmetric axion models in which the axino decays to a SM gauge boson and gaugino\cite{Choi:2008zq}. This scenario is quite interesting, the gluino has opened up an alternate decay chain through the bi-adjoint fermion $\tilde{g}\rightarrow \psi_0+ ~\gamma/Z\rightarrow g +\chi_1^0 +\gamma/Z$ and $\tilde{g}\rightarrow \psi^{\pm} + W^{\mp}\rightarrow g+ \chi_1^{\pm} +W^{\mp}$. There is a  gluino pair production signature which involves two gluons, two SM electroweak bosons and 2 winos, which may appear as jets plus missing energy or possibly jets plus long lived tracks. 

The heavier scalar bi-adjoint masses in our benchmark scenario have several possible decay paths. In the case that $m_{a_i}>m_{\tilde{g}}$ but $m_{a_i}<m_{\tilde{g}}+m_{\chi}$, decays through the superpotential operator involving a gluino and electro-weakino are suppressed by  phase space  in addition to the  two powers of the effective cut-off.  There are two types of two body decays open to the scalars. First, there is the tree level two body decay of the scalar to the bi-adjoint fermion and electroweakino. This follows through the normal supersymmetrized gauge interaction. The two body decay channel is open if if $m_{a_i}>m_{\tilde{\psi}}+m_{\chi}$.
Second, are the two body decays of the scalar bi-adjoint to two Standard Model gauge bosons. These decays follow through the dimension 4 superpotential operator and were discussed in \cite{Carpenter:2024qti}. The charged bi-adjoint scalar must decay to a W boson and gluon, $a^{\pm}\rightarrow g W^{\pm}$.  The neutral states decay to a gluon and a Z boson or a gluon and a photon, $a^0 \rightarrow g + Z, g+\gamma$.  CP odd neutral scalars decay through a coupling to one SM field dual field strength tensor and one field strength tensor- CP even neutral scalars decay through coupling two two SM field strength tensors. This type of decay is similar to decays that occur in supersymmetric axion models, where axions/saxions decay into into pairs  photons or a photon and Z boson.  We plot the branching fraction of a charged 2.8 TeV scalar into gW and $\psi^0 \chi_1^{\pm}$ in the figure below as a function of the effective cut-off.  In this benchmark point the bi-adjoint fermion mass is fixed a 2 TeV, with wino mass of 700 GeV.

\begin{center}
\includegraphics[width=0.5\linewidth]{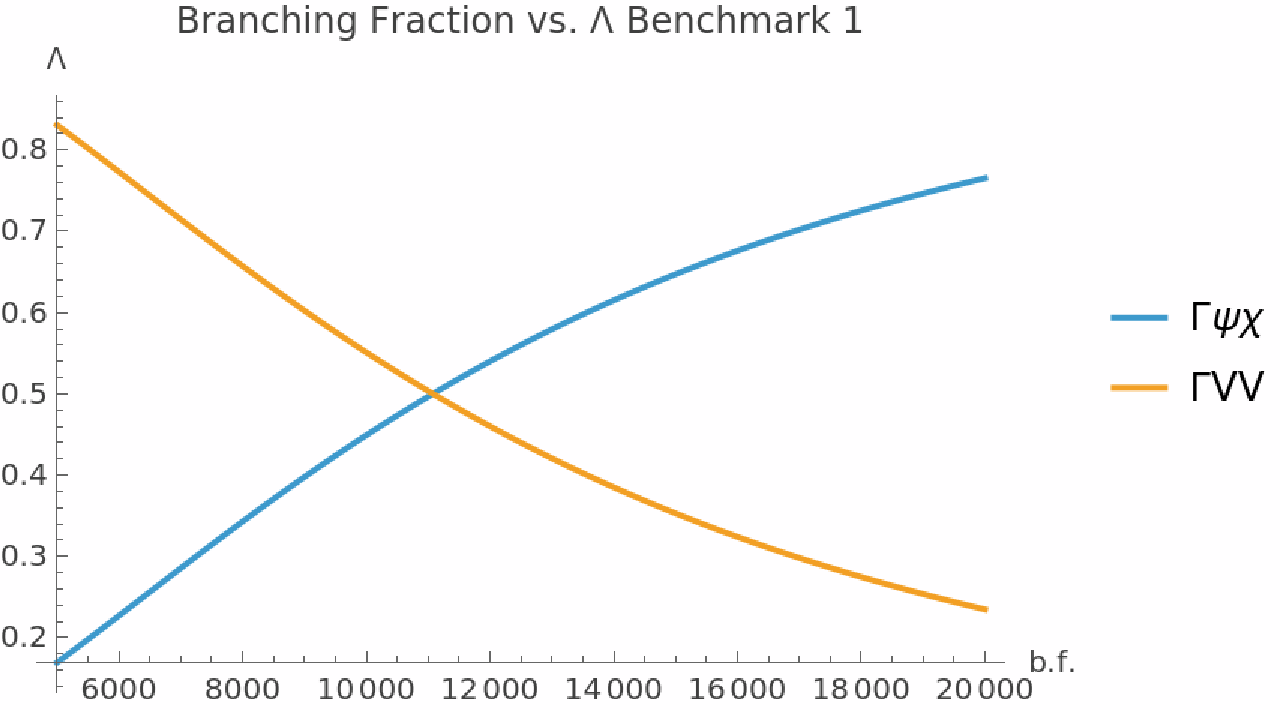}\\
Figure 11. Branching fractions of charged scalar to gW and $\psi\chi$ as a function of effective cut-off. Here the charged scalar mass is 2800 GeV, $m_{\psi}$=2000 GeV, and $m_{\chi}$=700 GeV. 
\end{center}

In the plot we see that for low-scale cut-offs the dominant decay mode is to two gauge bosons. As the effective cutoff is raised this channel is suppressed by 2 powers of the effective cut-off and $a\rightarrow \psi+ \chi$ becomes the dominant decay channel, though both branching fractions are order $10^{-1}$ in the $\Lambda=$5-20 TeV range. Theoretical lower mass bounds for scalar bi-adjoints decaying to vector bosons are difficult to establish. In our benchmark, of course, the high mass seems to be safe from current bounds. Perhaps the decays are  topologies are most similar to those of excited quarks, or vector-like quarks which decay to a SM boson and light quark. However we have run into obstacles matching the signature of a scalar octet decaying to a gluon and electroweak boson onto these searches. For, example many vector-like quark searches demand heavy flavor quarks instead of a light jets, for example \cite{ATLAS:2022hnn}. Some non-resonant EFT searches involve two photons and 2 quarks, which might apply to pair production, also seem to require heavy flavor quarks, or do not apply over a wide mass range like that in reference \cite{ATLAS:2023gzn}.As the authors discuss in\cite{Carpenter:2024qti}, dedicated searches are likely needed for light bi-adjoint scalars.

In the table below we have summarized the most likely decays of bi-adjoint states and the gluino in our benchmark point.

\begin{table}[h!]
    \centering
    \begin{tabular}{|c|c|}
    \hline
    BM1 mass hierarchy  \\
    \hline
    $m_{a^{\pm_2}_1,2} \approx m_{a^{0}_R,I}$> $m_{\tilde{g}}$ > $m_{\psi}$ > $m_{\chi^{\pm}}  \approx m_{\chi^0}$  \\

     $m_{a^{\pm_2}_1,2}, m_{a^{0}_R,I}>m_{\tilde{g}}+m_{\chi^{\pm/0}}$    \\
    \hline
    Decays \\
    \hline
    $a^{\pm}_{1,2}\rightarrow W^{\pm}g $  \\
    $a^{0}_{R,I}\rightarrow Z/\gamma + g $  \\
    $a^{0}_{R,I}\rightarrow \psi_{\pm} \chi^{\mp}_1$  \\
    $a^{\pm}_{R,I}\rightarrow \psi_{0} \chi^{\pm}_1, $  \\
    $\tilde{g} \rightarrow \psi_{\pm} W^{\mp}_1, \psi^{0} Z/\gamma$.   \\
    $\psi^{\pm} \rightarrow g\chi^{\pm}$  \\
    $\psi^{0} \rightarrow g \chi^{0}$  \\
    \hline
    \end{tabular}
    \caption{Parameters and Masses in Benchmark point}
\end{table}

\section{Glu-Winos in Dirac Gaugino Models} 

In the simplest model considered so far, we merely added the new chiral bi-adjoint field to the standard MSSM scenario. Though we do not do a full phenomenological analysis here, we will explore some new interactions in models where the chiral bi-adjoint couples to the chiral adjoints of Supersoft type models. In these models, additional chiral superfields in the adjoint representations of the SM gauge groups couple to SM gauginos and give them a Dirac mass.  These fields are canonically referred to as  $S$, $T$, and $O$; these are in the pure singlet, SU(2) triplet, and pure color octet representations of the SM gauge groups. Adding the glu-wino chiral bi-adjoint we have new chiral field content 

\begin{table}[h!]
    \centering
    \begin{tabular}{|c|c|c|}
    \hline 
         Chiral Field&  SU(3)x(SU(2)x(1) representation& components\\
          \hline
         A&  (8,3,0)& (a,$\psi_A$)\\
          \hline
         O&  (8,1,0)& (o,$\psi_O$)\\
          \hline
 T& (1,3,0)&(t,$\psi_T$)\\
  \hline
 S& (1,1,0)&(s,$\psi_S$)\\
  \hline
    \end{tabular}
    \caption{Chiral Fields Comprising the Adjoint Sector in bi-adjoint extended Dirac gaugino models}
    
\end{table}

All adjoint fields have R-charge 0. The super potential can contain R-breaking tri-linear terms for the standard S,T,and O adjoints, The standard terms are well known\cite{Benakli:2012cy}\cite{Bertuzzo:2014bwa}\cite{Carpenter:2015mna}\cite{Carpenter:2020evo}\cite{Benakli:2010gi}. To these we can add  new  trilinear $R$-breaking super-potential terms involving the bi-adjoint A,
\begin{align}
\begin{split}
W_A=&y_{AAO}AAO+ \\
&+y_{AAA}AAS+y_{ATO}ATO
\end{split}
\end{align}
in addition to canonical adjoint terms
\begin{align}
\begin{split}
W_{STO}=&\frac{y_{OOO}}{3}OOO++\frac{y_{SSS}}{3}S^3 +t_SS\\
&+y_{STT}STT+y_{SOO}SOO+\lambda_1 H_u T H_d+\lambda_2 H_u S H_d
\end{split}
\end{align}

Noting $tr[MMM]=0$ when M is an SU(2) adjoint.

 The SU(2) and U(1) adjoints $S$ and $T$ may get vacuum expectation values. The T vev is highly constrained by electroweak constraints. The AAS and AAT terms, upon vev insertion lead to mass contributions for the fermionic A field. Inserting the  T vev, the $ATO$ vertex leads to a small direct mixing of the neutral bi-adjoint fermion with the neutral ($8,1,0$) pure color adjoint fermion. 

Expanding out the new bi-adjoint superpotantial terms we have

\begin{align}
W\supset y_{ATO}(o\psi_A\psi_T  +t \psi_A\psi_O  + a\psi_O\psi_T )+\\
\nonumber y_{AAS}(2a\psi_A\psi_S  +s \psi_A\psi_A )+y_{AAT}(2a\psi_A\psi_T  +t \psi_A\psi_A ) \\
\nonumber + y_{AAO}(2a\psi_A\psi_O  +o \psi_A\psi_A )
\end{align}

As the $S$ and $T$ states mix with neutralinos and charginos, this gives further direct coupling of the scalar or fermionic bi-adjoint to the electroweak-inos. In particular the AAS term couples fermionic bi-adjoints to the S state which mixes with the bino. 

In addition to the four-scalar terms in the scalar potential that follow from the new bi-adjoint superpotential, we can also choose to add new A-like SUSY breaking terms in the scalar potential

\begin{equation}
V_A= A_{AAS}(saa)+ A_{AOT}(toa)
\end{equation}

The above term with the four-scalar potential terms arise from the superpotential produce various mass terms for the adjoint scalar components, including terms which mix the neutral bi-adjoint with the pure octet O. Mass terms arise from vev insertions of S,T and the Higgses, as well as the linear term $t_s$.

New scalar potential terms involving the bi-adjoint (assuming real couplings) are

\begin{align}
V\supset y_{AAS}(y_{SSS}s^{\dagger}s^{\dagger} aa+t_S^{\dagger}aa+y_{STT}aat^{\dagger}t^{\dagger}+\lambda_2 aah_u^{\dagger}h_d^{\dagger})\\
\nonumber y_{AAS}(y_{SSS}ss a^{\dagger}a^{\dagger}+t_S a^{\dagger}a^{\dagger}+y_{STT}a^{\dagger}a^{\dagger}tt+\lambda_2 a^{\dagger}a^{\dagger}h_uh_d) \\
\nonumber 
+
\nonumber  y_{ATO}(y_{STT}a t^{\dagger}os^{\dagger}+\lambda_2 )+
y_{ATO}(y_{STT}a^{\dagger} t o^{\dagger}s+\lambda_2 h_u a^{\dagger} h_d o^{\dagger}) 
\end{align}

We can see that these R-breaking tri-linear terms have the effect of splitting masses of real and imaginary neural bi-adjoints; and splitting the masses of the charged bi-adjoint states. The linear term $t_S$ also splits the masses.  The coupling $y_{AAS}$  splits the masses proportional to  Higgs vev insertions even in the absence of s and t vacuum expectation values. We also see that the coupling $y_{ATO}$  yields mixing between the neutral bi-adjoint scalars and the pure octets.

\subsection*{Additional Dimension 5 Operators for Standard Supersoft Adjoints}
For completion, we note that the dimension 4 superpotential operator in Section 2 has an analog for the standard chiral adjoint fields of supersoft supersymmetry. These operators will be R-symmetry preserving like the supersoft operators themselves. Most generally we can write the the dimension 4 superpotential terms
\begin{equation}
W\supset \frac{1}{\Lambda_{BB}}B_{\mu\nu}B^{\mu\nu}S+ \frac{1}{\Lambda_{WB}}B_{\mu\nu}W^{mu\nu}T+\frac{1}{\Lambda_{WW}}W_{\mu\nu}W^{\mu\nu}S\frac{1}{\Lambda_{GB}}G_{\mu\nu}B^{\mu\nu}O
\end{equation}

Were $G_{\mu\nu}$ is the SU(3) field strength tensor, $W_{\mu\nu}$ is the SU(2) field strength tensor and $B_{\mu\nu}$ is the U(1) field strength tensor. Each operator leads to component expansion similar to that exposited in Section 2.  We see that upon insertion of SM U(1) and SU(2) D-terms,  we get small Dirac masses for the adjoints, similar to supersoft Dirac masses.

These operators also allow the s and t scalars and psuedo-scalars to decay to pairs of SM electroweak gauge bosons, induce trilinear interactions between adjoint fermions-weakinos-and electroweak gauge bosons, and introduce a trilinear coupling between the scalar adjoints and electro-weakino pairs. The last operator involves the SU(3) adjoint O. This term allows the scalar adjoint to decay to a gluon and neutral electroweak boson. It induces trilinear couplings between the scalar adjoint, gluino, and neutralinos. It also induces  trilinear couplings between the fermionic octet adjoint, a gluino and neutral gauge boson or between a fermionic octet adjoint, a gluon and a neutralino. 

We leave detailed study of these interactions to future work, which follows in close analogy to what we have have computed in this paper. However, we note these are  the supersymmetric versions of dimension 5 operators that scalar adjoints coupling to SM gauge boson pairs in the di-boson portal\cite{Carpenter:2023giu}. Some study of electroweak adjoint coupling to pairs of electroweak bosons appears in \cite{Carpenter:2015gua}\cite{Carpenter:2021gpl}, but this an an area where most phenomenology is still untapped.

\subsection*{fermionic octet mass spectrum}
We will now briefly discuss the fermionic mass spectrum in Dirac Gaugino models with a bi-adjoint. Recalling that in Classic Dirac gaugino models the fermion octet mass parameters are given by the operators
\begin{equation}
L\supset m_{D3}\psi_O\lambda_3O+M_g\lambda_3\lambda_3
\end{equation}

Where $m_{D3}$ is the Dirac mass that mixes the pure octet fermion with the gluino, and $M_g$ is the R-breaking Majorana gluino mass, and $M_O$ the R-symmetry breaking pure octet mMjorana mass.

The most general mass matrix involving all fermionic neutral octet adjoints is:

\begin{center}
\begin{equation}
\nonumber
\begin{pmatrix}
M_g^2 & m_D+\frac{D_1}{\Lambda_{GBO}} & \frac{D_2}{\Lambda} \\
m_D+\frac{D_1}{\Lambda_{GBO}} & M_O^2+y_{OOS}S & y_{ATO}T \\
\frac{D_2}{\Lambda} &  y_{ATO}T  & M+y_{AAS} S 
\end{pmatrix}
\end{equation}
\end{center}

We note that the O-A mixing term is proportional to the SU(2) triplet T vev which is constrained to be very small due to electroweak precision constraints. We would now like to explore the fermionic mass matrix in a minimalistic limit of parameter space. Some versions of Dirac-gaugino models -like the Minimal Dirac Gaugino MSSM preserve R-symmetry outside of the Higgs sector and set all tri-linear adjoint terms in the superpotential to zero.\cite{Chalons:2018gez} while allowing A-like terms in the scalar potential. In these models Majorana masses for the gluino and adjoint fermions are forbidden.  Since the bi-adjoint fermions need a substantial Majorana mass, we must implicitly embed the bi-adjoint model into a Dirac Gaugino scenario that admits more R-breaking.  We choose the set the trilinear adjoint-superpotential couplings to zero while admitting Majorana masses for the gluino, pure octet adjoint and bi-adjoint.  This minimal scenario has choice of parameter most like the version of the Dirac gaugino scenario in reference \cite{Diessner:2017ske} for example.  We then have the fermionic mass matrix for neutral color octets using the (g, O, A) basis 

\begin{center}
\begin{equation}
\nonumber
\begin{pmatrix}
M_g & m_{D3}+\frac{D_1}{\Lambda_{GBO}} & \frac{D_2}{\Lambda} \\
m_{D3}+\frac{D_1}{\Lambda_{GBO}} & M_O & 0 \\
\frac{D_2}{\Lambda} &  0  & M
\end{pmatrix}
\end{equation}
\end{center}

From earlier arguments we see that the neutral bi-adjoint has only sub percent mixing with the gluino. We then have three mass eigen-states, the first two are approximately admixtures of only the gluino and pure octet adjoint O, while the third is the relatively unmixed neutral bi-adjoint. The masses are approximately equal to 

\begin{align}
m_a\approx\frac{1}{2}(M_g+M_O-\sqrt{4m_D^2+M_g^2-2M_gM_O+M_O^2})\\
\nonumber m_b\approx\frac{1}{2}(M_g+M_O+\sqrt{4m_D^2+M_g^2-2M_gM_O+M_O^2})\\
\nonumber m_c\approx M
\end{align}

Where we have defined the three neutral octet fermions mass eigenstates as $\psi_a^0, \psi_b^0, \psi_c^0$.The charged bi-adjoint fermions  $\psi_A^{\pm}$ have mass M. We can see that the approximate decoupling of the neutral bi-adjoint fermion holds even for superpotential trilinear couplings non-zero due to constraints on the vev of T,  In the limit that $tan\beta$=0 and that there are no trilinear superpotential couplings, the approximation of bi-adjoint decoupling will be exact.  The supersoft bi-adjoint operator in section 2 can  couple the mostly fermionic bi-adjoint  to $\psi_a$ and $\psi_b$ the linear combinations of the fermionic mass eignenstates which are admixtures the gluino and $\psi_O$ and an electroweak gauge boson.

In the region of parameter space with tri-linear adjoint superpotential couplings set to zero,
mixing between the neutral scalar bi-adjoint and pure octet adjoint scalar occur purely from effects of the supersoft operators. By integrating out the SU(3) D term in Lagrangian terms arising from the supersoft operators, there will be a mass mixing of order $m_{D3}\frac{D_2}{\Lambda}$ of the real octet and real neutral bi-ajoint.  This term is proportional to the  product of the Dirac masses for pure the octet adjoint and the bi-adjoint. The parameter space of the bi-adjoint model added to the Minimal Dirac Gaugino Supersymmetric Standard Model is quite large. We leave full a full phenomenological exploration to future work. We leave a full exploration of this model to future work

\section{Conclusions}
We have introduced the glu-winos, chiral superfields that are bi-adjoints of the Standard Model SU(3) and SU(2) gauge groups. Our model contains 3 new bi-adjoint fermions and a bi-adjoint scalar sector which includes 6 states-two pairs of unit charged bi-adjoints and a neutral scalar and pseudo-scalar bi-adjoint. We discussed couplings of the glu-wino to MSSM fields through a dimension 4 superpotential operator that couples the glu-winos to the SU(2) field strength tensors. This operator is an analog of the supersoft operator used in Dirac gaugino models.  We have written the Lagrangian for the most general model including supersymmetric and SUSY-breaking  glu-wino masses, and D-term potential terms. 

We find a variety of new interactions even in the minimal model. These include a small Dirac mass proportional to the SU(2) D term which mixes the neutral glu-wino with the gluino. We also find a variety of new three point interactions including a 3 point vertex that allows the scalar glu-winos to couple decay gluon and an electroweak gauge boson. We find three point interactions that allow scalar bi-adjoints to couple to a gluino and electroweakino. More three point interactions that allow the fermionic bi-adjoints to couple to a gluon and electroweakino or a gluino and electroweak gauge boson. We also find interesting couplings between the bi-adjoint scalars and the charged Higgs fields. 

We have explored the mass spectrum in the theory, and we have discussed how we may split the masses of scalar and pseudo-scalar neutral bi-adjoint scalars, as well as how we can split the masses of charged bi-adjoint scalar pairs. We have discussed particle mass hierarchies in a simplified supersymmetric mass spectrum.  We have also computed  particle decay widths for a benchmark point in our model and explored including possible new decay two body decays for gluinos into a bi-adjoint fermion and electroweak gauge boson.

We also embedded the bi-adjoint into supersymmetric models which contain Dirac gauginos. In these models we discussed superpotential and scalar potential coupling terms between the bi-adjoints and the pure SM adjoint chiral fields that are appear in Dirac gaugino scenarios. We briefly discussed some features of the mass spectrum in a minimal version of the Dirac-gaugino scenario.

In future work we plan to make detailed studies into  the glu-wino phenomenology. These include new benchmark scenarios for minimal MSSM embedding that include different mass hierarchies for the supersymmetric particles.  These also include and a more detailed study of the Dirac gaugino scenario, especially those for which the trilinear couplings are nonzero. 

\subsection*{Statement of Human Authenticity}
The authors performed all calculations in herein and wrote the entire article-no generative AI was used. All functions were plotted by humans. AI was not used beyond what is embedded in the  google search function for literature search. In this work the authors experimented with AI for different methods of creating Feynman diagrams. Gemini was used to create  particle/sparticle propogator stamps in powerpoint which we used to draw the Feynman diagrams through a by hand drop and drag method.  Powerpoint drawing objects will be made available upon request. 

\subsection*{Acknowledgments}
This work was partially supported by the OSU Department of Physics.

\bibliographystyle{JHEP}

\bibliography{biblq.bib}

@article{Fox_2002,
   title={Dirac Gaugino Masses and Supersoft Supersymmetry Breaking},
   volume={2002},
   ISSN={1029-8479},
   url={http://dx.doi.org/10.1088/1126-6708/2002/08/035},
   DOI={10.1088/1126-6708/2002/08/035},
   number={08},
   journal={Journal of High Energy Physics},
   publisher={Springer Science and Business Media LLC},
   author={Fox, Patrick J and Nelson, Ann E and Weiner, Neal},
   year={2002},
   month=aug, pages={035–035}
}

@article{Nelson:2002ca,
    author = "Nelson, Ann E. and Rius, Nuria and Sanz, Veronica and Unsal, Mithat",
    title = "{The Minimal supersymmetric model without a mu term}",
    eprint = "hep-ph/0206102",
    archivePrefix = "arXiv",
    reportNumber = "UW-PT-02-05, IFIC-02-12, FTUV-02-0319",
    doi = "10.1088/1126-6708/2002/08/039",
    journal = "JHEP",
    volume = "08",
    pages = "039",
    year = "2002"
}

@article{Chalons:2018gez,
    author = "Chalons, Guillaume and Goodsell, Mark D. and Kraml, Sabine and Reyes-Gonz{\'a}lez, Humberto and Williamson, Sophie L.",
    title = "{LHC limits on gluinos and squarks in the minimal Dirac gaugino model}",
    eprint = "1812.09293",
    archivePrefix = "arXiv",
    primaryClass = "hep-ph",
    doi = "10.1007/JHEP04(2019)113",
    journal = "JHEP",
    volume = "04",
    pages = "113",
    year = "2019"
}

@article{Diessner:2017ske,
    author = {Diessner, Philip and Kotlarski, Wojciech and Liebschner, Sebastian and St{\"o}ckinger, Dominik},
    title = "{Squark production in R-symmetric SUSY with Dirac gluinos: NLO corrections}",
    eprint = "1707.04557",
    archivePrefix = "arXiv",
    primaryClass = "hep-ph",
    reportNumber = "DESY-17-100",
    doi = "10.3204/PUBDB-2017-10328",
    journal = "JHEP",
    volume = "10",
    pages = "142",
    year = "2017"
}

@article{Benakli:2012cy,
    author = "Benakli, Karim and Goodsell, Mark D. and Staub, Florian",
    title = "{Dirac Gauginos and the 125 GeV Higgs}",
    eprint = "1211.0552",
    archivePrefix = "arXiv",
    primaryClass = "hep-ph",
    reportNumber = "BONN-TH-2012-22",
    doi = "10.1007/JHEP06(2013)073",
    journal = "JHEP",
    volume = "06",
    pages = "073",
    year = "2013"
}

@article{Bertuzzo:2014bwa,
    author = "Bertuzzo, Enrico and Frugiuele, Claudia and Gregoire, Thomas and Ponton, Eduardo",
    title = "{Dirac gauginos, R symmetry and the 125 GeV Higgs}",
    eprint = "1402.5432",
    archivePrefix = "arXiv",
    primaryClass = "hep-ph",
    reportNumber = "FERMILAB-PUB-14-353-T",
    doi = "10.1007/JHEP04(2015)089",
    journal = "JHEP",
    volume = "04",
    pages = "089",
    year = "2015"
}

@article{Carpenter:2015mna,
    author = "Carpenter, Linda M. and Goodman, Jessica",
    title = "{New Calculations in Dirac Gaugino Models: Operators, Expansions, and Effects}",
    eprint = "1501.05653",
    archivePrefix = "arXiv",
    primaryClass = "hep-ph",
    reportNumber = "OHSTPY-HEP-T-15-001",
    doi = "10.1007/JHEP07(2015)107",
    journal = "JHEP",
    volume = "07",
    pages = "107",
    year = "2015"
}

@article{Benakli:2010gi,
    author = "Benakli, K. and Goodsell, M. D.",
    title = "{Dirac Gauginos, Gauge Mediation and Unification}",
    eprint = "1003.4957",
    archivePrefix = "arXiv",
    primaryClass = "hep-ph",
    reportNumber = "DESY-10-044",
    doi = "10.1016/j.nuclphysb.2010.06.018",
    journal = "Nucl. Phys. B",
    volume = "840",
    pages = "1--28",
    year = "2010"
}

@article{Carpenter:2020evo,
    author = "Carpenter, Linda M. and Murphy, Taylor",
    title = "{Color-octet scalars in Dirac gaugino models with broken $R$ symmetry}",
    eprint = "2012.15771",
    archivePrefix = "arXiv",
    primaryClass = "hep-ph",
    doi = "10.1007/JHEP05(2021)079",
    journal = "JHEP",
    volume = "05",
    pages = "079",
    year = "2021"
}

@article{Carpenter:2021gpl,
    author = "Carpenter, Linda M. and Smylie, Matthew J. and Ramirez, Jesus Manuel Caridad and McDowell, Cameron and Whiteson, Daniel",
    title = "{New physics in triboson event topologies}",
    eprint = "2112.00137",
    archivePrefix = "arXiv",
    primaryClass = "hep-ph",
    doi = "10.1103/PhysRevD.105.075027",
    journal = "Phys. Rev. D",
    volume = "105",
    number = "7",
    pages = "075027",
    year = "2022"
}

@article{Carpenter:2015gua,
    author = "Carpenter, Linda M. and Colburn, Russell",
    title = "{Searching for Standard Model Adjoint Scalars with Diboson Resonance Signatures}",
    eprint = "1509.07869",
    archivePrefix = "arXiv",
    primaryClass = "hep-ph",
    reportNumber = "OHSTPY-HEP-T-15-006",
    doi = "10.1007/JHEP12(2015)151",
    journal = "JHEP",
    volume = "12",
    pages = "151",
    year = "2015"
}

@article{Carpenter:2024qti,
    author = "Carpenter, Linda M. and Schwind, Katherine",
    title = "{Strong-weak biadjoints, gluon-W resonances, and new asymmetric LHC production processes}",
    eprint = "2412.19896",
    archivePrefix = "arXiv",
    primaryClass = "hep-ph",
    doi = "10.1103/glnh-zg9n",
    journal = "Phys. Rev. D",
    volume = "113",
    number = "3",
    pages = "035015",
    year = "2026"
}

@article{Carpenter:2024hvp,
    author = "Carpenter, Linda M. and Schwind, Katherine",
    title = "{Unusual portals to new exotics, the $W$-gluon portal}",
    eprint = "2410.08195",
    archivePrefix = "arXiv",
    primaryClass = "hep-ph",
    month = "10",
    year = "2024"
}

@article{Carpenter:2023giu,
    author = "Carpenter, Linda M. and Murphy, Taylor and Smylie, Matthew J.",
    title = "{LEX-EFT: the Light Exotics Effective Field Theory}",
    eprint = "2302.01344",
    archivePrefix = "arXiv",
    primaryClass = "hep-ph",
    doi = "10.1007/JHEP08(2023)050",
    journal = "JHEP",
    volume = "08",
    pages = "050",
    year = "2023"
}

@article{Schwind:2026isl,
    author = "Schwind, Katherine and Carpenter, Linda M.",
    title = "{Exotic Portals for Hadronic Processes: The Gluon-Gluon and Gluon-Quark Portals}",
    eprint = "2611.31410",
    archivePrefix = "arXiv",
    primaryClass = "hep-ph",
    month = "11",
    year = "2026"
}

@article{Diaz-Cruz:2007rcq,
    author = "Diaz-Cruz, J. L. and Hernandez-Sanchez, J. and Moretti, S. and Rosado, A.",
    title = "{Charged Higgs boson phenomenology in Supersymmetric models with Higgs triplets}",
    eprint = "0710.4169",
    archivePrefix = "arXiv",
    primaryClass = "hep-ph",
    reportNumber = "SHEP-06-35, DCP-07-04, LPT-ORSAY-07-98",
    doi = "10.1103/PhysRevD.77.035007",
    journal = "Phys. Rev. D",
    volume = "77",
    pages = "035007",
    year = "2008"
}

@article{Sato:2012xf,
    author = "Sato, Ryosuke and Shirai, Satoshi and Tobioka, Kohsaku",
    title = "{Gluino Decay as a Probe of High Scale Supersymmetry Breaking}",
    eprint = "1207.3608",
    archivePrefix = "arXiv",
    primaryClass = "hep-ph",
    reportNumber = "IPMU-12-0134, UT-12-19",
    doi = "10.1007/JHEP11(2012)041",
    journal = "JHEP",
    volume = "11",
    pages = "041",
    year = "2012"
}

@article{Li:2024kpd,
    author = "Li, Juxiang and Song, Huayang and Su, Shufang and Su, Wei",
    title = "{Charged Higgs search in 2HDM}",
    eprint = "2412.04572",
    archivePrefix = "arXiv",
    primaryClass = "hep-ph",
    doi = "10.1007/JHEP05(2025)063",
    journal = "JHEP",
    volume = "05",
    pages = "063",
    year = "2025"
}

@article{Choi:2008zq,
    author = "Choi, Ki-Young and Kim, Jihn E. and Lee, Hyun Min and Seto, Osamu",
    title = "{Neutralino dark matter from heavy axino decay}",
    eprint = "0801.0491",
    archivePrefix = "arXiv",
    primaryClass = "hep-ph",
    reportNumber = "IFT-UAM-CSIC-08-01",
    doi = "10.1103/PhysRevD.77.123501",
    journal = "Phys. Rev. D",
    volume = "77",
    pages = "123501",
    year = "2008"
}

@article{Covi:2001nw,
    author = "Covi, Laura and Kim, Hang-Bae and Kim, Jihn E. and Roszkowski, Leszek",
    title = "{Axinos as dark matter}",
    eprint = "hep-ph/0101009",
    archivePrefix = "arXiv",
    reportNumber = "CERN-TH-2000-378, DESY-00-193, SNUTP-00-034",
    doi = "10.1088/1126-6708/2001/05/033",
    journal = "JHEP",
    volume = "05",
    pages = "033",
    year = "2001"
}

@article{ATLAS:2026hws,
    collaboration = "ATLAS",
    title = "{SUSY March 2026 Summary Plot Update}",
    reportNumber = "ATL-PHYS-PUB-2026-003",
    year = "2026"
}

@article{ATLAS:2022hnn,
    author = "Aad, Georges and others",
    collaboration = "ATLAS",
    title = "{Search for pair-production of vector-like quarks in pp collision events at s=13 TeV with at least one leptonically decaying Z boson and a third-generation quark with the ATLAS detector}",
    eprint = "2210.15413",
    archivePrefix = "arXiv",
    primaryClass = "hep-ex",
    reportNumber = "CERN-EP-2021-207",
    doi = "10.1016/j.physletb.2023.138019",
    journal = "Phys. Lett. B",
    volume = "843",
    pages = "138019",
    year = "2023"
}

@article{ATLAS:2023gzn,
    author = "Aad, Georges and others",
    collaboration = "ATLAS",
    title = "{Studies of new Higgs boson interactions through nonresonant HH production in the $ b\overline{b}\gamma \gamma $ final state in pp collisions at $ \sqrt{s} $ = 13 TeV with the ATLAS detector}",
    eprint = "2310.12301",
    archivePrefix = "arXiv",
    primaryClass = "hep-ex",
    reportNumber = "CERN-EP-2023-206",
    doi = "10.1007/JHEP01(2024)066",
    journal = "JHEP",
    volume = "01",
    pages = "066",
    year = "2024"
}

@article{CMS:2023mny,
    author = "Hayrapetyan, Aram and others",
    collaboration = "CMS",
    title = "{Search for supersymmetry in final states with disappearing tracks in proton-proton collisions at s=13{\,}{\,}TeV}",
    eprint = "2309.16823",
    archivePrefix = "arXiv",
    primaryClass = "hep-ex",
    reportNumber = "CMS-SUS-21-006, CERN-EP-2023-209",
    doi = "10.1103/PhysRevD.109.072007",
    journal = "Phys. Rev. D",
    volume = "109",
    number = "7",
    pages = "072007",
    year = "2024"
}

@article{Gerbush:2007fe,
    author = "Gerbush, Michael and Khoo, Teng Jian and Phalen, Daniel J. and Pierce, Aaron and Tucker-Smith, David",
    title = "{Color-octet scalars at the CERN LHC}",
    eprint = "0710.3133",
    archivePrefix = "arXiv",
    primaryClass = "hep-ph",
    reportNumber = "MCTP-07-29",
    doi = "10.1103/PhysRevD.77.095003",
    journal = "Phys. Rev. D",
    volume = "77",
    pages = "095003",
    year = "2008"
}

@article{Chen:2014haa,
    author = "Chen, Chien-Yi and Freitas, Ayres and Han, Tao and Lee, Keith S. M.",
    title = "{Heavy Color-Octet Particles at the LHC}",
    eprint = "1410.8113",
    archivePrefix = "arXiv",
    primaryClass = "hep-ph",
    reportNumber = "PITT-PACC-1406",
    doi = "10.1007/JHEP05(2015)135",
    journal = "JHEP",
    volume = "05",
    pages = "135",
    year = "2015"
}

@article{Manohar:2006ga,
    author = "Manohar, Aneesh V. and Wise, Mark B.",
    title = "{Flavor changing neutral currents, an extended scalar sector, and the Higgs production rate at the CERN LHC}",
    eprint = "hep-ph/0606172",
    archivePrefix = "arXiv",
    reportNumber = "UCSD-PTH-06-07, CALT-68-2601",
    doi = "10.1103/PhysRevD.74.035009",
    journal = "Phys. Rev. D",
    volume = "74",
    pages = "035009",
    year = "2006"
}

@article{Carpenter:2011yj,
    author = "Carpenter, Linda M. and Mantry, Sonny",
    title = "{Color-Octet, Electroweak-Doublet Scalars and the CDF Dijet Anomaly}",
    eprint = "1104.5528",
    archivePrefix = "arXiv",
    primaryClass = "hep-ph",
    doi = "10.1016/j.physletb.2011.08.030",
    journal = "Phys. Lett. B",
    volume = "703",
    pages = "479--485",
    year = "2011"
}

@article{Plehn:2008ae,
    author = "Plehn, Tilman and Tait, Tim M. P.",
    title = "{Seeking Sgluons}",
    eprint = "0810.3919",
    archivePrefix = "arXiv",
    primaryClass = "hep-ph",
    reportNumber = "ANL-HEP-PR-08-65, EDINBURGH-2008-43, NU-HEP-TH-08-08",
    doi = "10.1088/0954-3899/36/7/075001",
    journal = "J. Phys. G",
    volume = "36",
    pages = "075001",
    year = "2009"
}

@article{Hayreter:2018ybt,
    author = "Hayreter, Alper and Valencia, German",
    title = "{Color-octet scalar decays to a gluon and an electroweak gauge boson in the Manohar-Wise model}",
    eprint = "1810.04048",
    archivePrefix = "arXiv",
    primaryClass = "hep-ph",
    doi = "10.1103/PhysRevD.102.115033",
    journal = "Phys. Rev. D",
    volume = "102",
    number = "11",
    pages = "115033",
    year = "2020"
}

@article{Goncalves-Netto:2013nla,
    author = "Goncalves-Netto, Dorival and Lopez-Val, David and Mawatari, Kentarou and Wigmore, Ioan and Plehn, Tilman",
    title = "{Looking for leptogluons}",
    eprint = "1303.0845",
    archivePrefix = "arXiv",
    primaryClass = "hep-ph",
    doi = "10.1103/PhysRevD.87.094023",
    journal = "Phys. Rev. D",
    volume = "87",
    pages = "094023",
    year = "2013"
}

@article{Streng:1986my,
    author = "Streng, K. H.",
    title = "{Signals for Compositeness at $e P$ Colliders: Leptogluons and Colored Exotic Vector Bosons}",
    reportNumber = "PRINT-86-0969 (MUNICH)",
    doi = "10.1007/BF01411142",
    journal = "Z. Phys. C",
    volume = "33",
    pages = "247",
    year = "1986"
}

@article{Carpenter:2025aaq,
    author = "Carpenter, Linda M. and Schwind, Katherine",
    title = "{The Lepton-Gluon Portal Beyond Lepto-Gluons}",
    eprint = "2512.22112",
    archivePrefix = "arXiv",
    primaryClass = "hep-ph",
    month = "12",
    year = "2025"
}

@book{Wess:1992cp,
    author = "Wess, J. and Bagger, J.",
    title = "{Supersymmetry and supergravity}",
    isbn = "978-0-691-02530-8",
    publisher = "Princeton University Press",
    address = "Princeton, NJ, USA",
    year = "1992"
}

@article{Cao:2013wqa,
    author = "Cao, Junjie and Wan, Peihua and Yang, Jin Min and Zhu, Jingya",
    title = "{The SM extension with color-octet scalars: diphoton enhancement and global fit of LHC Higgs data}",
    eprint = "1303.2426",
    archivePrefix = "arXiv",
    primaryClass = "hep-ph",
    doi = "10.1007/JHEP08(2013)009",
    journal = "JHEP",
    volume = "08",
    pages = "009",
    year = "2013"
}

@article{Boughezal:2010kx,
    author = "Boughezal, Radja and Petriello, Frank",
    editor = {Bl{\"u}mlein, Johannes and Moch, Sven-Olaf and Riemann, Tord},
    title = "{Precise predictions for Higgs production in models with color-octet scalars}",
    eprint = "1006.5773",
    archivePrefix = "arXiv",
    primaryClass = "hep-ph",
    doi = "10.1016/j.nuclphysbps.2010.09.008",
    journal = "Nucl. Phys. B Proc. Suppl.",
    volume = "205-206",
    pages = "289--294",
    year = "2010"
}

@article{ATLAS:2026hnb,
    author = "Aad, Georges and others",
    collaboration = "ATLAS",
    title = "{Search for long-lived charginos and {\ensuremath{\tau}}-sleptons using final states with a disappearing track in pp collisions at $ \sqrt{s}=13 $ TeV with the ATLAS detector}",
    eprint = "2603.08315",
    archivePrefix = "arXiv",
    primaryClass = "hep-ex",
    reportNumber = "CERN-EP-2026-044",
    doi = "10.1007/JHEP07(2026)152",
    journal = "JHEP",
    volume = "07",
    pages = "152",
    year = "2026"
}

\end{document}